\documentclass[aip,pof,amsmath,amssymb,reprint,longbibliography]{revtex4-2}

\usepackage[T1]{fontenc}

\usepackage{amsfonts}
\usepackage{amsmath}
\usepackage{amsthm}
\usepackage{mathtools}
\usepackage{amscd}
\usepackage{graphicx}
\usepackage{color}
\definecolor{BLUE}{rgb}{0,0,1}
\usepackage{bm}
\usepackage{ulem}
\usepackage{natbib}
\usepackage{psfrag}
\usepackage{float}
\usepackage[font=small,labelfont=bf,format=plain,justification=raggedright]{caption}
\usepackage{tabularx}
\usepackage{makecell}
\usepackage{booktabs}
\usepackage{paralist}
\usepackage[colorlinks=true,linkcolor=blue]{hyperref}
\usepackage[english]{babel}
\usepackage{mathrsfs}
\usepackage{comment}

\usepackage{cleveref}

\begin{document}

\title{Linear Stability of Poiseuille–Rayleigh–Bénard–Marangoni Flow in a Film with a Radiative Free Surface}
\author{Saad Raza}
\email{saad.raza@univ-pau.fr}
\affiliation{Laboratoire des Sciences de l'Ing\'enieur Appliqu\'ees \`a la M\'ecanique et au G\'enie \'Electrique (SIAME), F\'ed\'eration IPRA-CNRS, Universit\'e de Pau et des Pays de l'Adour E2S UPPA, 64000 Pau, France}

\author{Pierre-Henri Cocquet}
\affiliation{Laboratoire des Sciences de l'Ing\'enieur Appliqu\'ees \`a la M\'ecanique et au G\'enie \'Electrique (SIAME), F\'ed\'eration IPRA-CNRS, Universit\'e de Pau et des Pays de l'Adour E2S UPPA, 64000 Pau, France}

\author{Valentin Musy}
\affiliation{IMT Nord Europe, Institut Mines-T\'el\'ecom, Universit\'e de Lille, Center for Energy and Environment, 59000 Lille, France}

\author{Nicolas Chauchat}
\affiliation{Laboratoire des Sciences de l'Ing\'enieur Appliqu\'ees \`a la M\'ecanique et au G\'enie \'Electrique (SIAME), F\'ed\'eration IPRA-CNRS, Universit\'e de Pau et des Pays de l'Adour E2S UPPA, 64000 Pau, France}

\author{Tom Lacassagne}
\affiliation{IMT Nord Europe, Institut Mines-T\'el\'ecom, Universit\'e de Lille, Center for Energy and Environment, 59000 Lille, France}

\author{Yves Le Guer}
\affiliation{Laboratoire des Sciences de l'Ing\'enieur Appliqu\'ees \`a la M\'ecanique et au G\'enie \'Electrique (SIAME), F\'ed\'eration IPRA-CNRS, Universit\'e de Pau et des Pays de l'Adour E2S UPPA, 64000 Pau, France}

\date{\today}

\begin{abstract}
We study the linear stability of a thin liquid film driven by a Poiseuille flow and heated from below,
whose free surface exchanges heat with the environment through Stefan--Boltzmann radiation in addition to
convection. The study of this radiative Poiseuille--Rayleigh--B\'enard--Marangoni configuration is motivated
by thin-film photobioreactors and related radiating thin-film processes, in which buoyancy and
thermocapillarity act together on a freely radiating surface. The nonlinear surface condition makes the
conduction base state depend on a single control parameter, $\eta = T_{amb}/\lvert\Delta T\rvert$, the ratio
of the ambient temperature to the imposed wall-to-ambient temperature difference, which fixes both the
base-state gradient and an effective Biot number. A normal-mode analysis yields the critical Rayleigh and
Marangoni numbers as functions of $\eta$ and of the roll orientation. For the Reynolds numbers considered,
longitudinal rolls are selected at onset, since the base shear enters only through the streamwise
wavenumber and leaves them unaffected. The buoyancy threshold decreases monotonically as the radiative loss
strengthens, whereas the thermocapillary threshold is non-monotonic: a destabilizing steepening of the base
gradient competes with a stabilizing growth of the surface damping, both arising from the same $T^4$ law,
and the non-monotonic behavior is a signature of the nonlinearity that a constant-Biot model cannot
reproduce. In physical variables, the self-consistent onset temperature difference decreases approximately
as $H^{-2}$ with film depth in thin films, owing to the thickness dependence of the base gradient. These
findings quantify how radiative and convective heat losses affect the system stability.
\end{abstract}

\maketitle

\section{Introduction}

Film flows, involving the motion of a thin liquid layer bounded by solid,
liquid, or gas interfaces, are ubiquitous in industrial processes, environmental
systems, and everyday life, from chocolate fountains
\cite{townsend2016chocolate} to environmental films such as lava flows and ice
sheets \cite{craster2009dynamics} and industrial falling-film exchangers
\cite{zhao2024falling}. In most of these applications, the flow is coupled with
the transfer of heat, momentum, mass, or chemical species.

As a first example, water films can be circulated over photovoltaic panels to
regulate and reduce the temperature of photovoltaic (PV) modules, thereby improving their
electrical efficiency while simultaneously recovering waste energy
\cite{en13102414}. A similar principle is employed at much lower temperatures in
liquefied natural gas (LNG) regasification processes, where a heated wall is used to evaporate condensed
gas back into the vapour phase \cite{li2022review}. In the wastewater treatment
and chemical industries, thin-film photocatalytic reactors \cite{OLA201516} and
ultraviolet (UV) disinfection reactors \cite{ELYASI20064741} involve the flow of water to be
treated over light-emitting diode (LED) or UV sources, with coupled radiation and mass transfer
phenomena \cite{pareek2008light}. Finally, thin-film photobioreactors provide
another example of a liquid layer flowing over a rigid substrate where coupled
energy and mass transfers take place \cite{ugwu2008photobioreactors, pruvost2017}: LED and/or
solar radiation, as well as gaseous carbon dioxide, must be transferred to the
liquid phase to promote microalgae growth. Under the action of light radiations, these photosynthetic microorganisms metabolize carbon dioxide to produce their own organic matter and oxygen (as a byproduct that must be removed from the liquid phase) \cite{benner2022}. The growth of a microalgae culture, i.e. the increase of the cell concentration with time continuously increases the fluid viscosity, possibly even inducing non-Newtonian behaviors to the culture medium \cite{adesanya2012, button2025}, especially for high cell concentrations, which can drastically alter the flow behavior and, consequently, all
of the transfer processes above. In all of these applications, understanding film dynamics, stability, and
transfer efficiency is of paramount importance. Owing to their small thickness,
film flows generally operate at low Reynolds numbers and are therefore typically
laminar, with transverse heat and mass transport intrinsically limited by
diffusion. However, and fortunately from a process-intensification perspective,
several thermo-capillary hydrodynamic instabilities can develop. These include
Kelvin--Helmholtz instabilities \cite{chandrasekhar1961} when two films flowing
at different velocities interact, Marangoni instabilities
\cite{pearson1958,scriven1964} when a liquid film possesses a free surface, and
Rayleigh--B\'enard instabilities \cite{rayleigh1916} in the presence of a
temperature gradient. Such instabilities are known to enhance transport by redistributing
momentum, generating transverse flows, and promoting mixing
\cite{ottino1989,ottino1990}. Their effect is particularly significant when they
lead to three-dimensional, time-dependent structures capable of producing
chaotic advection \cite{RevModPhys.89.025007,hsia2022}, a mechanism especially relevant in
low-Reynolds-number flows, where diffusion alone provides limited transverse
transport.

In many of the applications mentioned above, the film thickness must remain
relatively constant and evaporation must be minimised in order to maintain
transfer efficiency. While thermo-capillary instabilities in film flows have
been extensively studied over recent decades in the context of evaporating and
condensing heat exchangers \cite{oron1997,burelbach1988,kabov2002},
non-evaporating flowing liquid films have received considerably less attention,
particularly when subjected to external radiation sources (solar, infrared, or
LED irradiation) \cite{YANG201847}, despite many of the aforementioned
applications involving one or several radiation sources. In what follows, we
review the state of the art regarding flow instabilities in thin liquid films
bounded by a solid surface and a gas--liquid interface, possibly subjected to an
imposed temperature gradient and/or external radiation, providing the background
for our present contribution on the stability of the radiative
Poiseuille--Rayleigh--B\'enard--Marangoni (R-PRBM) problem.

When the upper boundary is a free surface and surface tension varies with
temperature, thermocapillary (Marangoni) stresses can drive convection even in
the absence of buoyancy. Pearson \cite{pearson1958} first showed that a
horizontal layer with a non-deformable free surface becomes unstable above a
critical Marangoni number, and Scriven \& Sternling \cite{scriven1964} extended
the analysis to surface deformation and surface viscosity. In flowing films
these thermocapillary stresses interact with the base shear, and heated falling
films develop rivulets, bumps and three-dimensional structures whose onset and
pattern have been characterized experimentally and numerically
\cite{kabov2002,zhang2007marangoni}. When the layer is instead heated from below, buoyancy drives the
Rayleigh--B\'enard instability \cite{rayleigh1916,chandrasekhar1961}. In the
presence of a mean flow the problem becomes the Poiseuille--Rayleigh--B\'enard
(PRB) configuration, whose onset, convective-roll orientation and heat-transfer
characteristics in ducts and channels have been studied extensively; a
comprehensive account is given in the review of Nicolas
\cite{nicolas2002bibliographical}, and subsequent experimental and numerical
work has detailed the roll patterns, transitions and heat-transfer correlations
in rectangular channels
\cite{bonnefoi2004poiseuille,taher2021poiseuille,zhang2023three,zhu2024heat}.
Recent studies have further examined the role of temperature-dependent
properties and asymmetric heating
\cite{benbeghila2025investigation,zhu2025stability}, as well as the effects of
cross-flow and thermal slip on the PRB threshold \cite{khan2021poiseuille}. A
recurring result is that the base shear breaks the horizontal isotropy of the
classical Rayleigh--B\'enard problem and selects the orientation of the
convective rolls, favouring rolls aligned with the flow. When a free surface and a wall-normal temperature gradient are present together,
buoyancy and thermocapillarity act simultaneously, giving the
Poiseuille--Rayleigh--B\'enard--Marangoni (PRBM) configuration. Bammou
{et al.} analyzed the longitudinal thermoconvective rolls of such a
mixed-convection flow in a horizontal channel with a free surface
\cite{bammou2013numerical}, and subsequently carried out a linear stability
analysis of the Poiseuille--B\'enard--Marangoni problem in an infinite liquid
film \cite{bammou2014linear}. These works established that the two mechanisms
reinforce one another at onset and that, as in the PRB case, the shear fixes the
orientation of the first convective pattern longitudinal rolls being selected
over transverse ones across the relevant parameter range. In all of these configurations the thermal forcing enters through the wall or
through a linear interfacial heat-transfer condition; the free surface is not
exposed to an external radiation source. Yet in the applications of interest here, namely photobioreactors, photocatalytic and UV reactors, and
the surface loses heat by nonlinear Stefan--Boltzmann ($T^4$) radiation.
Radiative transport in flowing films has so far been considered from a purely
thermal standpoint: Yang \& Yuen \cite{YANG201847}, for instance, showed that
in-depth radiative absorption significantly modifies the internal temperature
field of a laminar falling film, but without addressing hydrodynamic stability.
The stability of irradiated films has been examined in
other contexts: Atena \& Khenner \cite{atena2009thermocapillary} modelled the
thermocapillary dewetting of pulsed-laser-irradiated molten metal films, and
Saeki {et al.} \cite{saeki2013thermocapillary} analyzed the thermocapillary
instability of transparent films heated by substrate absorption, where optical
interference makes the stability vary periodically with the film thickness. These
studies, however, treat the long-wave deformational (rupture) mode of a
quiescent film, with radiation entering through absorption within the film or
substrate not the nonlinear Stefan--Boltzmann loss at a free surface, nor the
finite-wavelength convective rolls of a sheared film.

To the best of our knowledge, very few studies have addressed the complete coupling at work in these
systems: {radiation (solar, infrared, or LED) heats a flowing thin liquid film, either at its
boundaries or within its volume, while the free surface exchanges heat radiatively with its surroundings;
the resulting} temperature gradients generate thermocapillary (Marangoni) stresses, which in turn trigger
hydrodynamic instability and thereby modify the heat and radiation transfer. Most existing studies isolate
only one or two links in this chain: heated falling films without radiation \cite{kabov2002,zhang2007marangoni};
radiative heating of a film without a stability analysis \cite{YANG201847}; the stability of irradiated
films only in the long-wave deformational regime, without a base flow
\cite{atena2009thermocapillary,saeki2013thermocapillary}; evaporating and condensing films
\cite{burelbach1988}; or photobioreactor models without a detailed thermo-hydrodynamic treatment
\cite{ugwu2008photobioreactors, skifa2026transport}. {In particular, the effect of radiative heat exchange
at the free surface on the finite-wavelength buoyant--thermocapillary instability of a sheared,
non-evaporating film has not been quantified. Such configurations are relevant to} photobioreactors,
photocatalytic reactors, photovoltaic cooling systems, UV-disinfection devices, and LED-illuminated
biotechnological processes{, in which the thermal and hydrodynamic behaviour of the film affects both
thermal management and process performance}. The present paper takes a first step in this direction,
analyzing the linear stability of Poiseuille--Rayleigh--B\'enard--Marangoni flow in a film {heated from
below and losing heat at its free surface by convection and radiation. Volumetric absorption of radiation
within the film is not considered here and is left to future work.} The objective is to quantify the
influence of the linear or nonlinear radiative surface condition on the onset of convection through a
single control parameter $\eta = T_{amb}/|\Delta T|$, which sets both the base-state gradient and an
effective Biot number. The analysis identifies the roll orientation selected at onset, the opposite
responses of the buoyancy and thermocapillary thresholds to radiation, and the physically self-consistent
critical temperature difference.

The paper is organized as follows. Section~\ref{sec:model} presents the
governing equations and the dimensionless parameters that define the radiative
Poiseuille--Rayleigh--B\'enard--Marangoni model. Section~\ref{sec:base}
describes the base state, distinguishing the linearized and full
nonlinear radiative surface conditions. Section~\ref{sec:stability} formulates
the modal stability problem and the associated eigenvalue system.
Section~\ref{sec:results} discusses the results, emphasizing the roll
orientation selected at onset, the influence of the nonlinear radiative
condition on the buoyancy and thermocapillary thresholds, and the physically
self-consistent critical temperature difference. Concluding remarks are given in
Section~\ref{sec:conclusion}.

\section{Mathematical Model}
\label{sec:model}

The flow is described within the framework of the incompressible
Navier--Stokes equations under the Boussinesq approximation, coupled with an
advection--diffusion equation for temperature:
\begin{eqnarray}
0 &=& \nabla\cdot\mathbf{u},
\label{eq:mass-fluid}\\
\frac{D\mathbf{u}}{Dt} &=&
-\frac{1}{\rho}\nabla p + \nu\nabla^2\mathbf{u}
+ g\beta_T(T - T_{amb})\hat{\mathbf{z}},
\label{eq:mom-fluid}\\
\frac{DT}{Dt} &=& \kappa\nabla^2 T,
\label{eq:temp-fluid}
\end{eqnarray}
where $D_t(\cdot) = \partial_t(\cdot) + \mathbf{u}\cdot\nabla(\cdot)$ denotes
the material derivative, $\nu$ the kinematic viscosity, $\kappa$ the thermal
diffusivity, $\beta_T$ the thermal expansion coefficient, $g$ the
gravitational acceleration and $\hat{\mathbf{z}}=(0,0,1)$. The Boussinesq approximation retains density
variations only in the buoyancy term, with $T_{amb}$ as the reference
temperature.
\\
\begin{figure*}[!htb]
\centering
\includegraphics[width=\textwidth]{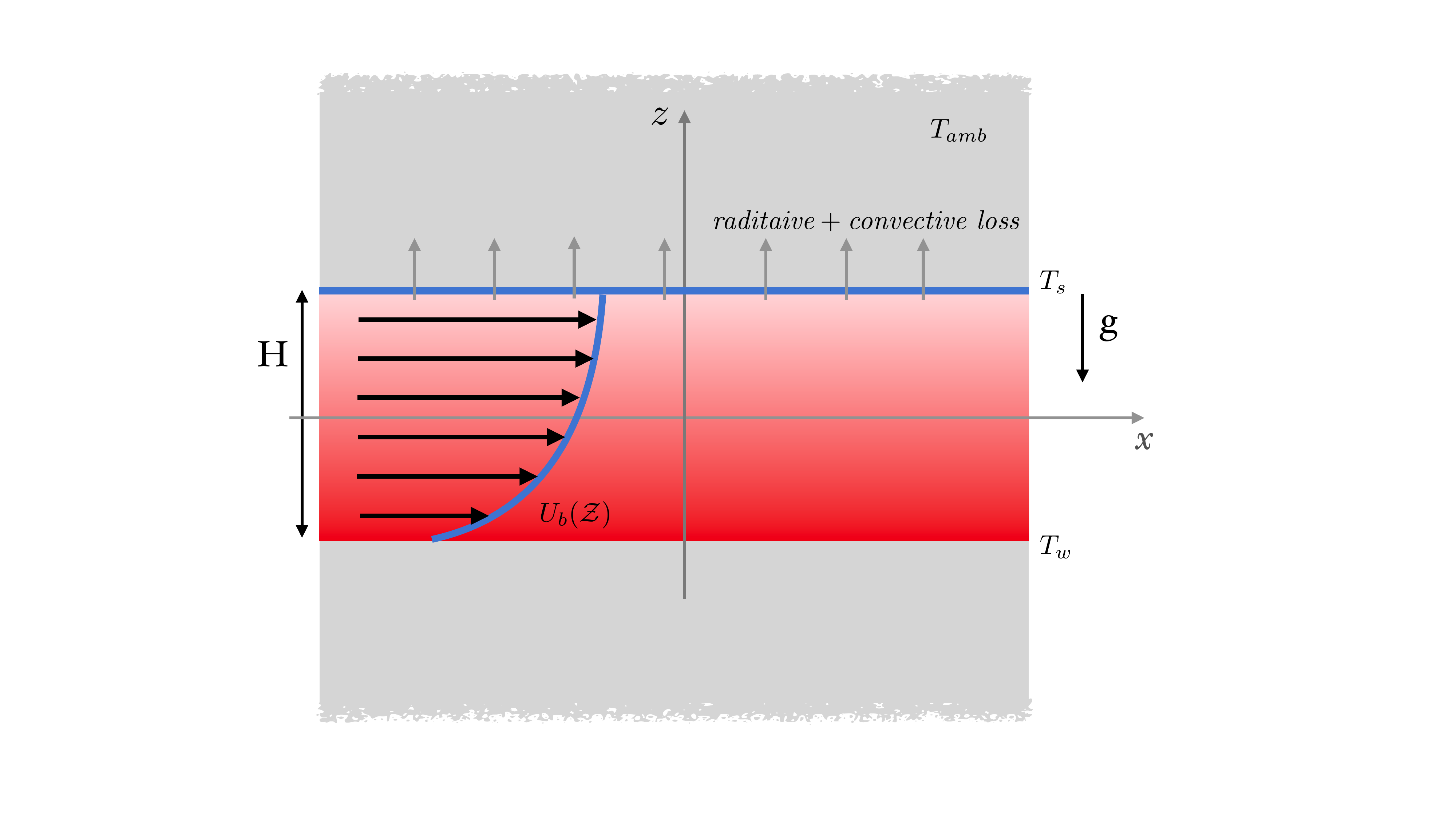}
\caption{Sketch of the Poiseuille--Rayleigh--B\'enard--Marangoni model system.
A liquid film of depth $H$ flows between a rigid heated wall at
$\mathcal{Z}=-1/2$, held at temperature $T_w$, and a free surface at
$\mathcal{Z}=+1/2$ carrying a temperature-dependent surface tension. The
surface, at temperature $T_s$, loses heat to the ambient at $T_{amb}$ by
radiation and by convection; $T_s$ is therefore an outcome of
the surface energy balance rather than an imposed value, and the imposed
temperature scale is $\Delta T = T_w - T_{amb}$. The base flow is the Poiseuille
profile $U_b(\mathcal{Z})$.}
\label{visual}
\end{figure*}

We assume the fluid occupies a three-dimensional channel bounded vertically by
two horizontal planes at $z = \pm H/2$, with gravity acting in the negative
$z$-direction. The domain is infinite in the horizontal directions $x$ and $y$,
consistent with the normal-mode framework. The lower boundary is a rigid
no-slip isothermal wall at temperature $T_w$, while the upper boundary is a flat
free surface. The boundary condition at the lower wall ($z = -H/2$) is
\begin{equation*}
u = v = w = 0, \qquad T = T_w.
\end{equation*}
At the upper free surface ($z = +H/2$), the normal velocity vanishes, $w = 0$,
and the tangential stresses are balanced by Marangoni stresses arising from
surface-tension gradients. The surface tension depends linearly on temperature as $\sigma = \sigma_0 - \gamma_T(T - T_{amb})$,
this linear dependence is accurate for pure water over $0$--$100\,^\circ$C, where $\gamma_T$ varies
by only about $10\,\%$ between $20$ and $50\,^\circ$C \citep{IAPWS2014, Kalova2022}. Since only the local
slope at the base surface temperature enters the linearized Marangoni condition, and the temperature
differences at onset are below $1$~K, the linear law holds in the present configuration; it may fail in
the presence of surface-active (surfactant) compounds for example released by microalgal cultures giving
\begin{equation*}
\mu\frac{\partial u}{\partial z} =
-\gamma_T\frac{\partial T}{\partial x},
\qquad
\mu\frac{\partial v}{\partial z} =
-\gamma_T\frac{\partial T}{\partial y}.
\end{equation*}
The thermal condition at the free surface accounts for both convective and
radiative heat exchange with the ambient at temperature $T_{amb}$:
\begin{equation}
k_f\frac{\partial T}{\partial z} =
-h_{conv}(T - T_{amb})
- \varepsilon\sigma_{SB}(T^4 - T_{amb}^4),
\label{eq:bc-full-rad}
\end{equation}
where $h_{conv}$ is the convective heat-transfer coefficient, $\varepsilon$ the
surface emissivity and $\sigma_{SB}$ the Stefan--Boltzmann constant. In order to help the reader to visualize the model system a schematic representation is provided in Figure~\ref{visual}

\subsection{Dimensionless system}
The model is rewritten in dimensionless form using the channel height $H$ {(hence the dimensionless coordinates are $\mathcal{Z}=z/H$ and the same formula holds for each coordinate)}, the
advective time scale $\mathcal{T} = tU_0/H$ and the fluid density $\rho$:
\begin{equation}
\mathbf{U} = \frac{\mathbf{u}}{U_0}, \quad
P = \frac{p}{\rho U_0^2}, \quad
\Theta = \frac{T - T_{amb}}{{|\Delta T|}},
\end{equation}
where $U_0$ is the maximum velocity of the Poiseuille base flow and
$\Delta T = T_{w} - T_{amb}$ is the temperature drop between the heated bottom 

wall ($T_w$) and the ambient ($T_{amb}$). With this scaling the {lower} wall is at
$\Theta = 1$ and the ambient reference at $\Theta = 0$; the free-surface temperature is not imposed but follows from the surface energy balance, and lies strictly between the two. The dimensionless governing equations
read
\begin{eqnarray}
0 &=& \nabla\cdot\mathbf{U},
\label{massfluidunperturb}\\
D_{\mathcal{T}}\mathbf{U} &=&
-\nabla P + \frac{1}{Re}\nabla^2\mathbf{U}
+ Ri\,\Theta\,\hat{\mathbf{Z}},
\label{momfluidunperturb}\\
D_{\mathcal{T}}\Theta &=&
\frac{1}{Re\,Pr}\nabla^2\Theta,
\label{energyfluidunperturb}
\end{eqnarray}
{where $D_{\mathcal{T}} = \partial_{\mathcal{T}} + \mathbf{U}\cdot \nabla \left(\cdot\right) $ and the system is}
subjected to the boundary conditions at the bottom wall $\mathcal{Z} = -1/2$,
\begin{equation}
U = V = W = 0, \qquad \Theta = 1,
\end{equation}
and at the free surface $\mathcal{Z} = +1/2$,
\begin{equation}
W = 0, \quad
\frac{\partial U}{\partial\mathcal{Z}} =
-\frac{Ma}{Pe}\frac{\partial\Theta}{\partial\mathcal{X}},
\quad
\frac{\partial V}{\partial\mathcal{Z}} =
-\frac{Ma}{Pe}\frac{\partial\Theta}{\partial\mathcal{Y}},
\end{equation}
{where the condition $W = 0$, together with the surface heat balance, effectively eliminates the normal-stress balance and implies that the free surface remains undeformed. We return to this point in Sec.\ref{sec:deformability} in which we will validate this assumption.} Radiative loss follows the Stefan--Boltzmann law. Substituting $T = T_{amb} +{| \Delta T|}\,\Theta = {| \Delta T|}\,(\Theta + \eta)$
into~\eqref{eq:bc-full-rad}, where
\begin{equation}
  \eta = \frac{T_{amb}}{|\Delta T|}
  \label{eq:eta}
\end{equation}
is the ratio of the ambient temperature to the imposed temperature drop, the
dimensionless surface condition becomes nonlinear in temperature,
\begin{equation}
\frac{\partial\Theta}{\partial\mathcal{Z}}
= -Bi_{conv}\,\Theta
- R_d\left[(\Theta + \eta)^4 - \eta^4\right].
\label{eq:bc-nonlinear-dimless}
\end{equation} Equation~\eqref{eq:bc-nonlinear-dimless} reduces to a
linear Robin condition once linearized.

The dimensionless parameters are
\begin{equation}
Re = \frac{U_0 H}{\nu}, \quad
Pr = \frac{\nu}{\kappa}, \quad
Pe = Re\,Pr = \frac{U_0 H}{\kappa}, \quad
Ri = \frac{g\beta_T\Delta T\,H}{U_0^2},
\label{eq:params1}
\end{equation}

\begin{equation}
Ma = \frac{\gamma_T\,\Delta T\,H}{\mu\kappa},
\quad
Bi_{conv} = \frac{h_{conv}\,H}{k_f},
\quad
R_d = \frac{\varepsilon\sigma_{SB}(\Delta T)^3 H}{k_f}
    = \frac{C}{\eta^3},
\label{eq:params2}
\end{equation}
where $Bi_{conv}$ is the convective Biot number and $R_d$ the radiation number, characterizing respectively the convective and radiative heat exchange at the
free surface, and
\begin{equation}
C \equiv \frac{\varepsilon\sigma_{SB}\,H\,T_{amb}^3}{k_f}
\label{eq:Cdef}
\end{equation}
the $\Delta T$-independent radiation parameter, fixed by the geometry, fluid and
ambient temperature. Since $R_d = C/\eta^3$, the radiative loading along a sweep
in $\eta$ is governed by the single fixed group $C$.
Here $Re$ characterizes the Poiseuille flow strength, $Pr$ is a fluid property,
$Pe = Re\,Pr$ measures advective relative to diffusive heat transport, $Ri$
measures buoyancy relative to inertia, $Ma$ quantifies thermocapillary driving. The Richardson number relates to the Rayleigh number
$Ra = g\beta_T\Delta T H^3/(\nu\kappa)$ through
\begin{equation}
Ri = \frac{Ra}{Re^2\,Pr}.
\label{eq:Ri-Ra}
\end{equation}
In total there are five control parameters $(Re,\;Ra,\;Pr,\;Ma,\;Bi^{*})$, with
$Ri$ appearing in the governing equations via~\eqref{eq:Ri-Ra} and $Bi^{*}$ the
effective surface Biot number defined in~\eqref{eq:Bi-star} below.

\section{Base state}
\label{sec:base}
A basic stationary solution of
\eqref{massfluidunperturb}--\eqref{energyfluidunperturb} is the plane Poiseuille
profile
\begin{equation}
U_b(\mathcal{Z}) = -\mathcal{Z}^2 + \mathcal{Z} + \frac{3}{4},
\end{equation}
with a conductive temperature profile that is linear in $\mathcal{Z}$ in all
cases, since the bulk balance $d^2\Theta_b/d\mathcal{Z}^2 = 0$ is unaffected by
the surface condition. Writing $\Theta_b(\mathcal{Z}) = A\,\mathcal{Z} + B$, the
bottom condition $\Theta_b(-1/2)=1$ fixes
\begin{equation}
B = 1 + \tfrac{1}{2}A,
\label{eq:B-from-A}
\end{equation}
so that the surface temperature is
$\Theta_{b,s} \equiv \Theta_b(+1/2) = \tfrac{1}{2}A + B = 1 + A$. Only the slope
$A$ remains to be determined by the surface heat balance.

\paragraph{Linearized radiation ($\eta \gg 1$).}
When the surface temperature drop is small compared with the absolute ambient
temperature, the $T^4$ law linearizes and the surface condition becomes the
constant-Biot Robin condition $\partial_{\mathcal{Z}}\Theta_b = -Bi\,\Theta_b$,
with $Bi = Bi_{conv} + Bi_{rad}$ and
$Bi_{rad} = 4\varepsilon\sigma_{SB}T_{amb}^3 H/k_f = 4R_d\,\eta^3$. The base
profile is then the classical result
\begin{equation}
\Theta_b(\mathcal{Z}) =
\frac{2+Bi}{2(1+Bi)} - \frac{Bi}{1+Bi}\,\mathcal{Z}.
\label{eq:Thetab-lin}
\end{equation}

\paragraph{Full nonlinear radiation (general $\eta$).}
For arbitrary $\eta$ the base profile remains linear,
$\Theta_b = A\mathcal{Z}+B$ with $B = 1 + A/2$, but the slope $A$ is fixed by the
nonlinear surface heat balance
\begin{equation}
\mathcal{R}(A) = A + Bi_{conv}(A+1) +
R_d\!\left[(A + 1 + \eta)^4 - \eta^4\right] = 0,
\label{eq:A-nonlinear}
\end{equation}
whose physical root lies in $A \in (-1,0)$. Equation~\eqref{eq:A-nonlinear}
holds for all $\eta$ and reduces to~\eqref{eq:Thetab-lin} as $\eta \gg 1$, where
$(A+1+\eta)^4 - \eta^4 \approx 4\eta^3(A+1)$ and hence
$R_d[(A+1+\eta)^4-\eta^4] \to Bi_{rad}(A+1)$. The nonlinearity is therefore
significant only for $\eta \lesssim 1$ ($\Delta T$ comparable to $T_{amb}$), and
is a modest correction in the near-linear regime $\eta \gg 1$.

\paragraph{Large $\Delta T$ ($\eta\to 0$).} 
{The limiting case $\eta\to 0$ occurs if $\Delta T\to +\infty$. To get the limiting base temperature, we use that $R_d = C/\eta^3$ to recast \eqref{eq:A-nonlinear} as
\begin{equation}\label{eq:A-small_eta}
\mathcal{K}(A)=\eta^3 A +  \eta^3 Bi_{conv}(A+1) +
C\!\left[(A + 1 + \eta)^4 - \eta^4\right] = 0. 
\end{equation}
Note that $\mathcal{K}(-1)=-\eta^3$ so that the gradient of the base temperature converges to $-1$ as $\eta\to 0$ and thus the base temperature converges toward $\Theta_b(\mathcal{Z})=-\mathcal{Z}+1/2$. We can also get this base temperature profile by noting that \eqref{eq:bc-nonlinear-dimless} is equivalent to 
$$
\eta^3\frac{\partial\Theta_b}{\partial\mathcal{Z}}
= -Bi_{conv}\eta^3\,\Theta
- C\left[(\Theta_b + \eta)^4 - \eta^4\right]\ \text{at}\ \mathcal{Z}=\frac{1}{2}. 
$$
This gives that, as $\eta\to0$, the base temperature at the top surface satisfies $\lim_{\eta\to 0} \Theta_b(1/2) = 0$ and since $\partial_{\mathcal{Z}\mathcal{Z}} \Theta_b = 0$ together with $ \Theta_b(-1/2)=1$, we get that  $\Theta_b(\mathcal{Z})=-\mathcal{Z}+1/2$.}

For any $\delta > 0$ and $T_w > T_{amb}$, since $\eta = T_{amb}/(T_w - T_{amb})$,
\begin{eqnarray}
  \eta \le \delta &\iff& T_{amb} \le \frac{\delta}{1+\delta}\,T_{w}, \\
  \eta \ge \delta &\iff& T_{amb} \ge \frac{\delta}{1+\delta}\,T_{w},
\end{eqnarray}
so that $\eta$ can be made as small as desired by taking $T_w$ sufficiently large
compared with $T_{amb}$, and as large as desired by taking $T_w \to T_{amb}$. The
nonlinear regime $\eta \lesssim 1$ thus corresponds to a strongly heated wall,
and the near-linear regime $\eta \gg 1$ to a weak imposed temperature drop.

For a liquid water film, one could have $T_w$ as close to $T_{amb}$ as wanted hence having $|\Delta T|\approx 0$ which results in $\eta\to +\infty$.
The accessible range of $\eta$ can still be bounded from below by the
requirement that the fluid remain liquid,
$0\,^{\circ}\mathrm{C} < T < 100\,^{\circ}\mathrm{C}$. With $T_{amb} = 298\,
\mathrm{K}$ and a wall temperature kept below boiling, the temperature contrast
satisfies $\Delta T = T_w - T_{amb} \lesssim 75\,\mathrm{K}$, restricting the
physically admissible values to$4 \lesssim \eta$, which lies
entirely within the near-linear regime.
The strongly nonlinear range
$\eta \lesssim 4$ would
require wall temperatures of several hundred kelvin (e.g.\ $\eta = 1$ demands
$T_w = 2T_{amb} \approx 596\,\mathrm{K}$) and is therefore not realizable in an
aqueous film. {Accordingly, the range $\eta<1$, where the nonlinearity of the radiative law is strongest, is retained as a theoretical parameter study of the model. Applying these results to real high-temperature films would require non-aqueous fluids with their own thermophysical properties, together with temperature-dependent properties and non-Boussinesq effects, which are not included here.}

Crucially, $\eta$ is lowered not only by heating the wall but
also by cooling the ambient. Under the liquid-water constraint the smallest
attainable value, $\eta_{\min} = T_{amb}/(T_{\mathrm{boil}} - T_{amb})$ with
$T_{\mathrm{boil}} = 373\,\mathrm{K}$, falls from $\eta_{\min} \approx 4$ at
$T_{amb} = 25\,^{\circ}\mathrm{C}$ to $\eta_{\min} \approx 2.7$ at
$0\,^{\circ}\mathrm{C}$. A cold ambient therefore extends the accessible range to
somewhat smaller $\eta$, where the radiative nonlinearity is a larger though
still moderate correction.

\section{Modal Stability Analysis}
\label{sec:stability}

Having defined the base state, we examine its linear stability by decomposing all
variables into base state and small-amplitude perturbations represented as normal
modes,
\begin{equation}
\xi'(\mathcal{X},\mathcal{Y},\mathcal{Z},t)
= \xi^n(\mathcal{Z})\,
e^{i(k_x\mathcal{X} + k_y\mathcal{Y}) + \lambda \mathcal{T}} + \text{c.c.},
\label{eq:normalmodes}
\end{equation}
where $\xi' = \{u', v', w', p', \Theta'\}$, $k_x$ and $k_y$ are real wavenumbers,
$k^2 = k_x^2 + k_y^2$, $D = d/d\mathcal{Z}$, and
$\lambda = \lambda_r + i\lambda_i$ is the complex eigenvalue with $\lambda_r$ the
growth rate and $\lambda_i$ the oscillation frequency. The base flow is unstable
when $\lambda_r > 0$.

Substituting \eqref{eq:normalmodes} into the linearized governing equations
yields
\begin{eqnarray}
ik_x u^n + ik_y v^n + Dw^n &=& 0,
\label{eq:nm1} \\
(\lambda + ik_x U_b)u^n + w^n DU_b &=&
-ik_x p^n + \frac{1}{Re}(D^2-k^2)u^n,
\label{eq:nm2} \\
(\lambda + ik_x U_b)v^n &=&
-ik_y p^n + \frac{1}{Re}(D^2-k^2)v^n,
\label{eq:nm3} \\
(\lambda + ik_x U_b)w^n &=&
-Dp^n + \frac{1}{Re}(D^2-k^2)w^n + Ri\,\Theta^n,
\label{eq:nm4} \\
(\lambda + ik_x U_b)\Theta^n + w^n D\Theta_b &=&
\frac{1}{Re\,Pr}(D^2-k^2)\Theta^n.
\label{eq:nm5}
\end{eqnarray}

\subsection{Problem reduction}

The system \eqref{eq:nm1}--\eqref{eq:nm5} is reduced to two equations in $w^n$
and $\Theta^n$ by eliminating $u^n$, $v^n$ and $p^n$ algebraically. Multiplying
\eqref{eq:nm2} by $ik_x$ and \eqref{eq:nm3} by $ik_y$, adding, and using
continuity~\eqref{eq:nm1} gives an equation in $w^n$ and $p^n$ only; combining
with~\eqref{eq:nm4} to eliminate $p^n$ yields
\begin{equation}
\lambda\,(D^2-k^2)w^n =
\frac{1}{Re}(D^2-k^2)^2 w^n
- ik_x\left[U_b(D^2-k^2) - D^2U_b\right]w^n
- \frac{Ra}{Re^2\,Pr}\,k^2\,\Theta^n,
\label{eq:OS}
\end{equation}
and
\begin{equation}
\lambda\,\Theta^n =
\frac{1}{Re\,Pr}(D^2-k^2)\Theta^n
- ik_x U_b\,\Theta^n
- w^n D\Theta_b.
\label{eq:energy}
\end{equation}
The boundary conditions at the bottom wall $\mathcal{Z} = -1/2$ are
\begin{equation}
w^n = Dw^n = \Theta^n = 0.
\label{eq:bc-bot}
\end{equation}
At the free surface $\mathcal{Z} = +1/2$, two cases are considered depending on
the radiation treatment.

\medskip
\noindent\textbf{Case 1 --- Linearized radiation ($\eta \gg 1$):}
\begin{equation}
w^n = 0, \quad
D^2w^n + k^2\frac{Ma}{Pe}\,\Theta^n = 0,
\quad
D\Theta^n + Bi\,\Theta^n = 0,
\label{bc-linear-rad}
\end{equation}
with $Bi = Bi_{conv} + Bi_{rad}$ and
$Bi_{rad} = 4\varepsilon\sigma_{SB}T_{amb}^3 H/k_f$.

\medskip
\noindent\textbf{Case 2 --- Nonlinear radiation (general $\eta$):}
\begin{equation}
w^n = 0, \quad
D^2w^n + k^2\frac{Ma}{Pe}\,\Theta^n = 0,
\quad
D\Theta^n + Bi^*\,\Theta^n = 0,
\label{bc-nonlinear-rad}
\end{equation}
where the effective Biot number for the perturbation is
\begin{equation}
Bi^* = Bi_{conv} + \frac{4\varepsilon\sigma_{SB}T_{s}^3\,H}{k_f},
\label{eq:Bi-star}
\end{equation}
with $T_{s} = T_{amb} + \Delta T\,\Theta_b(1/2)$ the free-surface temperature obtained from the nonlinear
base state~\eqref{eq:A-nonlinear}, where $\Theta_b(1/2)=1+A$. The difference between
$Bi^*$ and the linear-radiation Biot number $Bi=Bi_{conv}+4C$ arises because the
perturbation condition is linearized about the true free-surface temperature $T_{s}$ rather than
$T_{amb}$; equivalently,
\begin{equation*}
Bi^* = Bi_{conv} + 4R_d(\eta + A + 1)^3 = Bi_{conv} + 4C\left(1+\frac{1+A}{\eta}\right)^3,
\end{equation*}
which recovers $Bi$ for $\eta \gg 1$. $Bi^*$ is therefore not an independent parameter: it is set by
$Bi_{conv}$, $C$ and $\eta$ through the base state.

The system \eqref{eq:OS}--\eqref{bc-nonlinear-rad} constitutes a generalized
eigenvalue problem, admitting the dispersion relation
\begin{equation}
\mathcal{D}(k_x, k_y, \lambda, Re, Pr, Ra, Ma, Bi^*) = 0.
\label{eq:dispersion}
\end{equation}

\subsection{Numerical Methodology}
\label{sec:numerics}

The eigenvalue problem~\eqref{eq:OS}--\eqref{eq:energy} is solved with a shooting method based on built-in
functions of \textit{Mathematica}, as has been employed in previous studies \citep{alves2019identifying, RAZA2026105660, raza2025impact, sraza}. The system is first changed from a
boundary-value problem into an initial-value one by rewriting the wall conditions as
\begin{equation}
w^n=Dw^n=0,\quad D^2w^n=\mathfrak{C}_1,\quad D^3w^n=\mathfrak{C}_2,\qquad
\Theta^n=0,\quad D\Theta^n=\mathfrak{C}_3\qquad\text{at }\mathcal{Z}=-1/2 .
\label{eq:ic}
\end{equation}
The constants $\mathfrak{C}_1$, $\mathfrak{C}_2$ and $\mathfrak{C}_3$ must then be chosen such that the solution
satisfies the three free-surface conditions~\eqref{bc-linear-rad}-~\eqref{bc-nonlinear-rad} at $\mathcal{Z}=+1/2$. Since this is an eigenvalue
problem, one constant remains undetermined, and the eigenfunctions are normalized by setting $\mathfrak{C}_3=1$. Two
unknown real parameters, the frequency $\omega$ (with $\lambda=-\mathrm{i}\omega$ at neutrality) and the critical
parameter, $Ra$ or $Ma$, are then determined together with the complex constants $\mathfrak{C}_1$ and
$\mathfrak{C}_2$.

Two built-in procedures are employed. The function \textit{NDSolve} integrates the equations from $\mathcal{Z}=-1/2$
to $\mathcal{Z}=+1/2$ with the initial conditions~\eqref{eq:ic}, using a built in stiffness-switching scheme with a working
precision of 20 digits; this defines a real vector whose six elements are the real and imaginary parts of the
residuals of conditions~\eqref{bc-linear-rad}-~\eqref{bc-nonlinear-rad}. The function \textit{FindRoot} then searches for the values of the unknowns that cancel this vector. The eigenvalue (either $Ra$ or $Ma$, depending on the case) and the frequency $\lambda$ are obtained numerically for a prescribed wave number $k$; minimizing the threshold above $k$ gives the critical condition, e.g. \ $(Ra_c,\lambda_c,k_c)$.\\

A Galerkin method\citep{Hirata_Alves_Delenda_Ouarzazi_2015} is also employed, both to validate the results
and to provide initial estimates for the shooting method. The amplitudes are expanded as
$w^n=\sum_{i=0}^{N-1}a_i\,\phi_i$ and $\Theta^n=\sum_{i=0}^{N-1}b_i\,\psi_i$, with
$\phi_i=(1+2\mathcal{Z})^2(1-2\mathcal{Z})P_i(2\mathcal{Z})$ and $\psi_i=(1+2\mathcal{Z})P_i(2\mathcal{Z})$,
$P_i$ being Legendre polynomials, which satisfy the wall conditions and $w^n=0$ on the free surface. The
Marangoni and heat-balance conditions at the free surface are not imposed on the basis; they are
introduced as natural boundary conditions in the weak form obtained by integrating by parts. Projection
onto the same functions, with the integrals evaluated by Gauss--Legendre quadrature, yields a generalized
matrix eigenvalue problem for $\lambda$, in which $Ra$ and $Ma$ appear linearly; the neutral value is the
one for which the leading eigenvalue satisfies $\lambda_r=0$, and the critical value is obtained by
minimizing over the wavenumber. The results are converged to at least six significant digits for
$N\geq 16$ and are reported for $N=60$. Both methods show excellent quantitative agreement, as shown in Table~\ref{tab:shooting_galerkin}.

\begin{table}[htbp!]
\centering
{{
\caption{{Numerical results for the critical values at $Re=100$ for thermocapillary ($Ra=0$),
buoyancy-driven ($Ma=0$) and coupled ($Ra=1000$) onset of longitudinal and transverse rolls, at three
values of $\eta$. We compare results from the shooting method (SM) and the Galerkin method (GM, $N=60$).
The relative difference is $|X_{SM}-X_{GM}|/X_{SM}$, with $X=Ma_c$ or $Ra_c$.}}
\begin{tabular}{llcccc}
\hline
& & $\eta$ & SM & GM & rel.\ diff. \\
\hline
$Ra=0$, $Ma_c$    & Longitudinal & 0.3 & 322.51    & 322.51    & $1\times10^{-5}$ \\
                  &              & 30  & 427.96    & 427.93    & $7\times10^{-5}$ \\
                  &              & 100 & 430.45    & 430.42    & $8\times10^{-5}$ \\
                  & Transverse   & 0.3 & 1547.46   & 1547.39   & $5\times10^{-5}$ \\
                  &              & 30  & 2741.02   & 2740.77   & $9\times10^{-5}$ \\
                  &              & 100 & 2760.71   & 2760.47   & $9\times10^{-5}$ \\
\hline
$Ma=0$, $Ra_c$    & Longitudinal & 0.3 & 1746.33   & 1746.22   & $6\times10^{-5}$ \\
                  &              & 30  & 3350.50   & 3350.20   & $9\times10^{-5}$ \\
                  &              & 100 & 3374.56   & 3374.26   & $9\times10^{-5}$ \\
                  & Transverse   & 0.3 & 78161.08  & 78154.51  & $8\times10^{-5}$ \\
                  &              & 30  & 178111.57 & 178094.83 & $9\times10^{-5}$ \\
                  &              & 100 & 179548.41 & 179531.76 & $9\times10^{-5}$ \\
\hline
$Ra=1000$, $Ma_c$ & Longitudinal & 0.3 & 148.57    & 148.56    & $9\times10^{-5}$ \\
                  &              & 30  & 308.10    & 308.07    & $1.1\times10^{-4}$ \\
                  &              & 100 & 310.76    & 310.72    & $1.1\times10^{-4}$ \\
\hline
\end{tabular}
\label{tab:shooting_galerkin}
}}
\end{table}

\section{Results and discussion}
\label{sec:results}
In this study, some parameters are kept constant: $Pr=7$, $Bi_{conv}=0.167$ and
$C=0.0238$. The parameters varied are $\eta$, $Re$ and the orientation angle $\theta$. Unless otherwise
stated.
Throughout, the base state is the linear conduction profile
$\Theta_b(\mathcal{Z}) = A\,\mathcal{Z} + (1 + A/2)$, whose slope $A$ is the
physical root in $(-1,0)$ of the quartic surface energy balance
\begin{equation}
  A + Bi_{\mathrm{conv}}(A+1)
    + R_d\!\left[(A + 1 + \eta)^4 - \eta^4\right] = 0 ,
  \label{eq:quartic}
\end{equation}
and the disturbance field sees the effective (linearized) Biot number
\begin{equation}
  Bi^{*} = Bi_{\mathrm{conv}} + 4 R_d\,(\eta + A + 1)^3 ,
  \qquad R_d = C/\eta^3 .
  \label{eq:bistar}
\end{equation}
Both $A$ and $Bi^{*}$ therefore descend from the {same} nonlinear $T^4$
law: the full quartic fixes the base gradient, while its derivative, evaluated
at the base surface temperature, fixes the damping felt by the perturbations.
This dual role is the origin of most of the behavior described in what follows.

\subsection{Buoyancy onset and orientation selection}

\begin{figure}[htbp]
  \centering
  \includegraphics[width=0.5\textwidth]{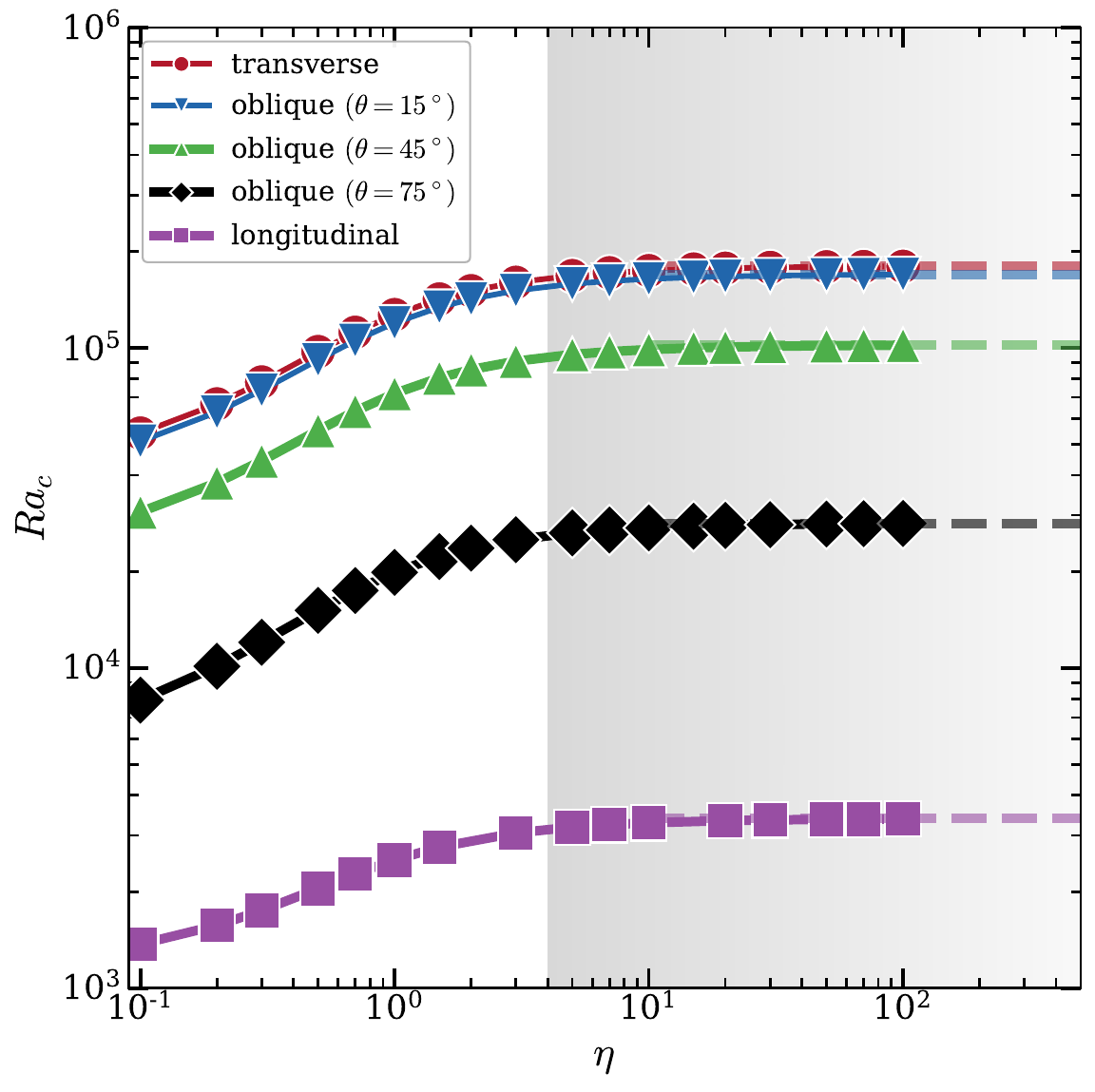}
\caption{Critical Rayleigh number $Ra_c$ versus the radiation parameter $\eta$, which sets the effective
Biot number $Bi^{*}=Bi_{\mathrm{conv}}+4R_d(\eta+A+1)^3$, for disturbances with wavevector
$(k_x,k_y)=k(\cos\theta,\sin\theta)$ at an angle $\theta$ to the flow, the roll axes being at
$90^\circ-\theta$ to the flow: transverse rolls ($\theta=0^\circ$), oblique rolls
($\theta=15^\circ, 45^\circ, 75^\circ$) and longitudinal rolls ($\theta=90^\circ$), at $H=10\,$mm,
$Re=100$, $Pr=7$, $Ma=0$. Dashed lines mark the linear-radiation limit $\eta\to\infty$, where
$Bi^{*}\to Bi_{\mathrm{conv}}+4C$. The shaded region, $\eta\gtrsim 4$, marks the range of
$\eta$ physically accessible to an aqueous film ($0\,^\circ\mathrm{C}<T<100\,^\circ\mathrm{C}$,
$T_{amb}=298$~K).}
  \label{fig:rac_eta}
\end{figure}

Figure~\ref{fig:rac_eta} shows the critical Rayleigh number at $Ma = 0$ {and $Re=100$} as a function of
$\eta = T_{\mathrm{amb}}/{|\Delta T|}$, for roll orientations from transverse ($k_x = k$) through oblique
($\theta = 15^\circ, 45^\circ, 75^\circ$) to longitudinal ($k_x = 0$){, which span the range of
orientations between the two limiting cases}.

Two features are immediate. First, $Ra_c$ increases monotonically with $\eta$ for all orientations and
saturates for $\eta \gtrsim 10$. {The mechanism is transparent: for $\eta \gg 1$, the base gradient $A$, the
solution of \eqref{eq:quartic}, can be sought as $A = A_0 + A_1\eta^{-1} + A_2 \eta^{-2}+\cdots$. Inserting
this expansion and identifying terms of equal order gives
$$
A = -\frac{Bi_{conv} + 4C}{1 + Bi_{conv} + 4C}
-\frac{1}{\eta} \frac{6C}{(1 + Bi_{conv} + 4C)^3}
- \frac{1}{\eta^2}\frac{4C(1 + Bi_{conv}-14C)}{(1 + Bi_{conv} + 4C)^5} + \cdots
$$
Therefore, as $\eta\to +\infty$ ($|\Delta T|\to 0$), the radiative loss becomes linear in the surface
temperature, the effective Biot number tends to $Bi_{conv}+4C$, and the base state becomes
$\eta$-independent; the plateau is the linear-radiation limit, in which radiation remains present through
the term $4C$.} Conversely, decreasing $\eta$ strengthens the radiative loss, steepens the base gradient
$|A|$, and lowers the buoyancy threshold by {a factor of $2.5$ to $3.3$, depending on the orientation,}
between $\eta = 100$ and $\eta = 0.1$. Nonlinear radiation is thus destabilizing for the buoyancy mode over
the whole range.

Second, the orientations order strictly as
\begin{equation*}
  Ra_c^{\,\mathrm{long}} < Ra_c^{\,75^\circ} < Ra_c^{\,45^\circ}
  < Ra_c^{\,15^\circ} < Ra_c^{\,\mathrm{trans}} ,
\end{equation*}
uniformly in $\eta$, and the threshold rises monotonically as the roll axis is rotated away from the
streamwise direction. The shear enters only through the streamwise wavenumber $k_x = k\cos\theta$;
longitudinal rolls have $k_x = 0$, so the advection term $\mathrm{i}k_x U_b$ vanishes identically and they
are untouched by the base flow. {Since the buoyancy and thermocapillary terms are isotropic, a roll of
orientation $\theta$ at Reynolds number $Re$ is equivalent to a transverse roll at the reduced Reynolds number
$Re\cos\theta$, with the same critical values (a Squire-type transformation; for instance, $\theta=45^\circ$
at $Re=100$ and $\theta=0^\circ$ at $Re=70.71$ give the same $Ra_c$ and $k_c$). Every other orientation is
therefore stabilized through the effective Reynolds number $Re\cos\theta$, and since the transverse
threshold increases with $Re$, the longitudinal mode is the selected pattern at onset for all $\eta$ and for
the Reynolds numbers considered ($Re\leq100$).} The Poiseuille flow does not itself destabilize the layer
({at these Reynolds numbers} it is far below the Tollmien--Schlichting threshold
$Re_c \approx 5772$\cite{orszag1971}), but it breaks the horizontal isotropy of the
Rayleigh--B\'enard--Marangoni problem and selects streamwise rolls.

\subsection{Thermocapillary onset: a non-monotonic threshold}

\begin{figure}[htbp]
  \centering  \includegraphics[width=\textwidth]{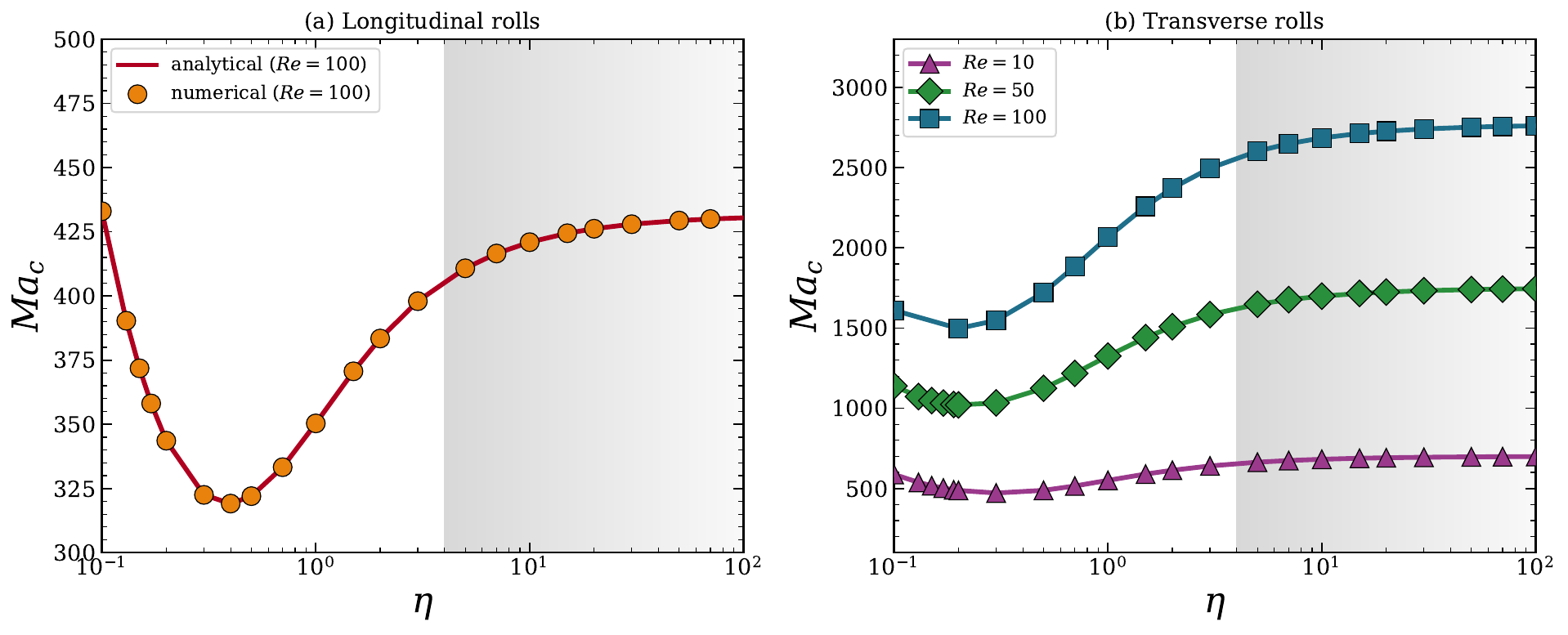}
 \caption{Critical Marangoni number $Ma_c$ as a function of the radiation control
  parameter $\eta$ at $Ra = 0$, for a layer of depth $H = 10$~mm.
  (a)~Longitudinal rolls ($k_x = 0$, stationary onset): the closed-form
  analytical result (line) and the numerical result (markers) coincide to within
  plotting accuracy. The threshold is strongly non-monotonic, with a minimum near
  $\eta \approx 0.4$ and comparable values ($Ma_c \approx 430$) at both small and
  large $\eta$.
  (b)~Transverse rolls ($k_x = k$, oscillatory onset) at three Reynolds numbers;
  the dip deepens as $Re$ decreases (from $\approx 8\%$ at $Re = 100$ to
  $\approx 25\%$ at $Re = 10$), as weaker shear stabilization exposes the same
  radiative competition that drives the longitudinal minimum.
  In both panels the shaded band, $\eta\gtrsim 4$, marks the range
  of $\eta$ accessible to a aqueous film ($T_{amb} = 298$~K, wall below
  boiling); the minima lie outside it and are attainable only in high-temperature
  or non-aqueous films.}
  \label{fig:mac_eta}
\end{figure}

Figure~\ref{fig:mac_eta} shows the critical Marangoni number at $Ra = 0$.
Figure~\ref{fig:mac_eta}(a) gives the longitudinal mode. For $k_x = 0$ the
advection term vanishes identically, the onset is stationary, and the
disturbance problem reduces to a constant-coefficient system whose solvability
condition can be written in closed form,
\begin{equation}
  Ma\bigl(k;\,Bi^{*},A\bigr)
  = \frac{4k\,\bigl(k\cosh k + Bi^{*}\sinh k\bigr)\,\bigl(-2k + \sinh 2k\bigr)}
         {A\,\bigl(k^{3}\cosh k - \sinh^{3} k\bigr)} ,
  \label{eq:Ma-neutral}
\end{equation}
where $A < 0$ is the base-state gradient and $Bi^{*}$ the effective Biot
number, both fixed by $\eta$ through Eqs.~\eqref{eq:quartic}
and~\eqref{eq:bistar}; the expression is positive for the physical root
$A \in (-1,0)$. The critical values follow by minimization,
$Ma_c(\eta) = \min_{k>0} Ma(k;\,Bi^{*}(\eta), A(\eta))$, with $k_c$ the
minimizing wavenumber. 

It is worth noting that the critical Marangoni from \eqref{eq:Ma-neutral} does not depend on the Reynolds number. Indeed, the critical Marangoni is obtained from the eigenfunctions $w^n,\Theta^n$ which satisfy \eqref{eq:OS}-\eqref{eq:energy}-\eqref{eq:bc-bot}-\eqref{bc-nonlinear-rad}, from which the Reynolds number only appears in \eqref{eq:OS}-\eqref{eq:energy}. Since $Ra=0$, $k_x=0$ and $\lambda=0$, the latter reduce to 
$$
 0 =
\frac{1}{Re}(D^2-k^2)^2 w^n,\ 0 =
\frac{1}{Re\,Pr}(D^2-k^2)\Theta^n
- w^n D\Theta_b,
$$
and since $Re\,Pr = Pe$ is fixed, the eigenfunctions $w^n,\ \Theta^n$ do not depend on $Re$ and thus so does the critical Marangoni.

The analytical curve and the numerical result {(see Figure \ref{fig:mac_eta})} are in excellent agreement, and Eq.~\eqref{eq:Ma-neutral} reduces to the classical
values $Ma_c = 79.61$ at $k_c = 1.99$ (Pearson~\cite{pearson1958}: $Bi^{*} = 0$, $A = -1$) and
$Ma_c = 150.68$ at $k_c = 2.39$ ($Bi^{*} = 2$, $A = -1$) in the appropriate
limits {which further validate the numerical simulations}. In sharp contrast with the buoyancy threshold, $Ma_c(\eta)$ is non-monotonic. It
falls from $Ma_c \approx 433$ at $\eta = 0.1$ to a minimum $Ma_c \approx 319$ at
$\eta \approx 0.4$, then rises again to a plateau $Ma_c \approx 430$ for
$\eta \gtrsim 10$; the excursion above the minimum is $\approx 36\%$ at both ends
of the range. The two limits are numerically close but physically unrelated: the
small-$\eta$ rise is driven by the divergence of the effective Biot number as
$\eta \to 0$ (Sec.~\ref{sec:decomp}), the large-$\eta$ plateau by the saturation
of the base gradient, and the intervening minimum defines a temperature contrast
of maximal thermocapillary susceptibility. This feature is absent from any
linearized-radiation model, in which $Bi$ is held constant, and is therefore a
direct consequence of the nonlinear radiative condition. The location of this minimum invites a physical caveat. Reading
$\eta$ as a temperature ratio (Sec.~\ref{sec:base}), a liquid water film is
restricted to $4 \lesssim \eta \lesssim 32$, since the wall must remain below
boiling ($\Delta T \lesssim 75$~K at $T_{amb} = 298$~K); the minimum near
$\eta \approx 0.4$ therefore lies outside the range accessible to water, as
indicated by the shaded band in Fig.~\ref{fig:mac_eta}. High-boiling-point
liquids such as liquid metals, however, sustain far larger temperature contrasts
and can reach $\eta \lesssim 1$, so the strongly nonlinear regime and the
$Ma_c$ minimum is physically accessible in such non-aqueous films; comparable
high-temperature, radiatively heated films arise, for instance, in the
pulsed-laser processing of molten metal layers
\cite{atena2009thermocapillary,saeki2013thermocapillary}. The practical
consequence thus differs by application: aqueous photobioreactors operate in the
near-linear window $\eta \gtrsim 10$, where the radiative nonlinearity is only a
few-percent correction to $Ma_c$, whereas the minimum becomes operative only in
high-temperature or non-aqueous irradiated films.\\
Figure~\ref{fig:mac_eta}(b) shows the critical Marangoni number for transverse
rolls, which couple to the base flow. In contrast to the stationary
longitudinal onset, the transverse onset is oscillatory in time at neutrality
$\lambda_r = 0$ while the frequency $\lambda_i \neq 0$ and admits no closed
form.  The same non-monotonicity is present, but the shear controls both its depth and
the absolute level of the threshold. The threshold rises with increasing
Reynolds number the minimum moves from $Ma_c \approx 472$ at $Re = 10$ to
$\approx 1021$ at $Re = 50$ and $\approx 1497$ at $Re = 100$ because stronger
shear more effectively suppresses the streamwise-varying transverse rolls. At
the same time the dip becomes progressively shallower, from $\approx 25\%$ at
$Re = 10$ to $\approx 12\%$ at $Re = 50$ and only $\approx 8\%$ at $Re = 100$.
The critical wavenumber and the onset frequency follow the same trend: at the
minimum, $k_c$ falls from $4.6$ at $Re = 100$ to $2.6$ at $Re = 10$ and the
frequency magnitude $|\lambda_i|$ from $4.51$ to $2.42$
(Table~\ref{tab:transverse}), both approaching their longitudinal values as the
shear weakens. The interpretation is that the radiative competition responsible for the
minimum resides in the base state and is therefore common to all orientations,
but for sheared modes it is superposed on a large, weakly $\eta$-dependent
shear stabilization which progressively masks it. Consistently, as $Re$ is
reduced the transverse mode converges toward the shear-free longitudinal limit
in three independent respects: its threshold falls toward the longitudinal
range ($Ma_c \approx 472$ at $Re = 10$, against $319$--$433$ for the
longitudinal mode), its critical wavenumber falls from $k_c \approx 4.5$ to
$k_c \approx 2.4$, approaching the longitudinal values $k_c \approx 2.1$--$2.7$,
and its dip deepens from $\approx 8\%$ toward the $\approx 36\%$ of the
longitudinal curve. The longitudinal mode is thus the clean probe of the radiative physics, and the transverse results confirm
that the non-monotonicity of $Ma_c$ is intrinsic to the nonlinear radiative surface condition, through the
base gradient and the effective Biot number it sets, rather than an artifact of any particular orientation:
all transverse curves also exhibit a minimum, located at $\eta\approx0.2$--$0.3$ depending on $Re$.

\subsection{Origin of the non-monotonicity}
\label{sec:decomp}

The mechanism is exposed by factorizing Eq.~\eqref{eq:Ma-neutral}. Writing
$A = -|A|$ for the physical root, the neutral relation separates into
\begin{equation}
  Ma_c = \frac{1}{|A|}\;\mathcal{B}\!\left(k_c, Bi^{*}\right),
  \qquad
  \mathcal{B}(k,Bi^{*}) =
  \frac{4k\,\bigl(k\cosh k + Bi^{*}\sinh k\bigr)\bigl(2k - \sinh 2k\bigr)}
       {k^3\cosh k - \sinh^3 k} ,
  \label{eq:factor}
\end{equation}
in which $1/|A|$ is the {base-gradient factor} it multiplies the
production term $-w\,\mathrm{d}\Theta_b/\mathrm{d}\mathcal{Z}$ in the
disturbance energy equation and $\mathcal{B}$ is the {Biot factor},
which carries the surface boundary condition and is the classical
unit-gradient threshold evaluated at $Bi^{*}$. 

\begin{figure}[htbp]
  \centering
  \includegraphics[width=\textwidth]{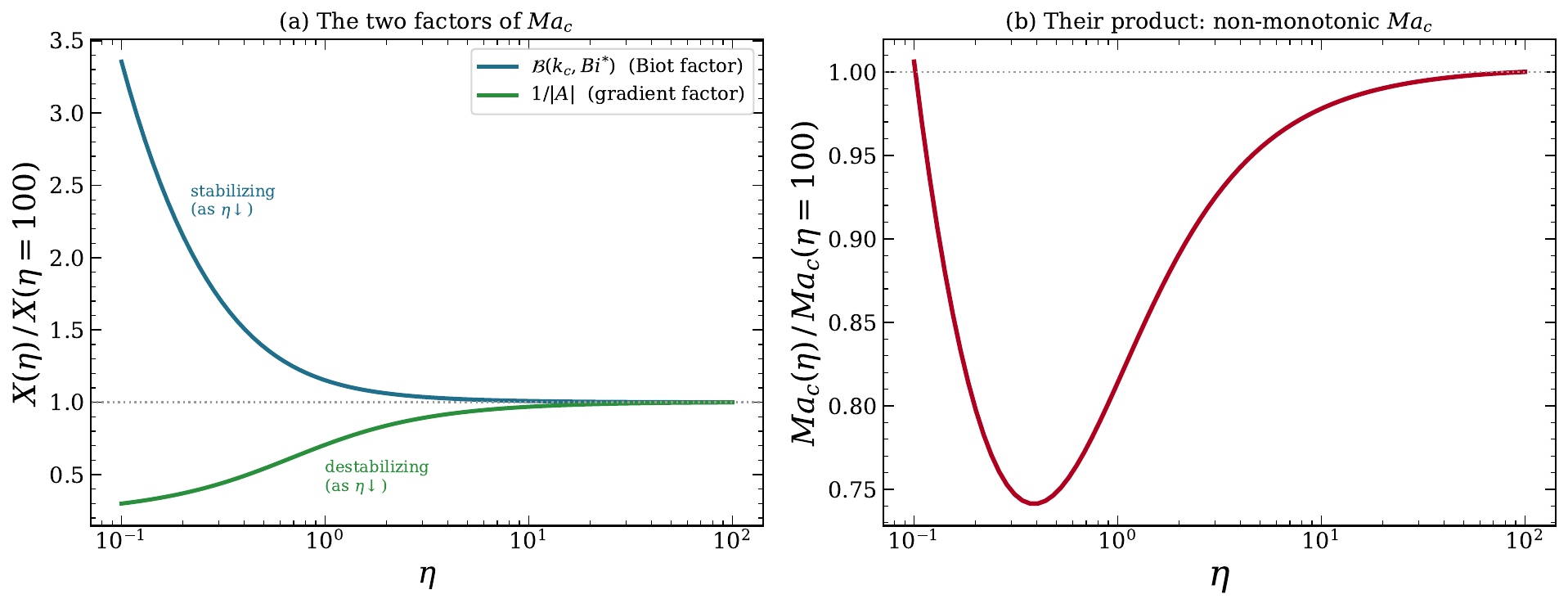}
  \caption{Decomposition of the longitudinal critical Marangoni number,
  $Ma_c = \mathcal{B}(k_c,Bi^{*})/|A|$, Eq.~\eqref{eq:factor}.
  \textbf{(a)}~The two factors, each plotted as the ratio $X(\eta)/X(\eta{=}100)$
  of its value to that at $\eta = 100$, where $X$ denotes either the Biot factor
  $\mathcal{B}(k_c,Bi^{*})$ or the gradient factor $1/|A|$.
  \textbf{(b)}~Their product, $Ma_c(\eta)/Ma_c(\eta{=}100)$.}
  \label{fig:decomp}
\end{figure}

Figure~\ref{fig:decomp}(a) plots each factor normalized by its value at
$\eta = 100$, so that the two, which differ by more than an order of magnitude in
absolute size, may be compared on a single axis. As $\eta$ decreases the two
factors move in opposite directions. The gradient factor falls to about 30\% of
its reference value: stronger radiative cooling steepens the base gradient, a
rising fluid parcel carries a larger temperature contrast, and $Ma_c$ is
lowered, so the layer is destabilized. Simultaneously the Biot factor rises to
more than three times its reference value: through $R_d \sim \eta^{-3}$ the
surface becomes an increasingly efficient heat sink, surface temperature
perturbations are erased before they can generate the surface-tension gradients
that drive the flow, and $Ma_c$ is raised, so the layer is stabilized. Crucially, the destabilizing channel
saturates, the base gradient being bounded by $|A| < 1$, whereas the stabilizing
channel does not: since $(\eta + A + 1)^3 \to (A+1)^3$ as $\eta \to 0$ while
$R_d = C/\eta^3$ diverges, the effective Biot number grows without bound,
\begin{equation}
  \lim_{\eta \to 0} \eta^3\, Bi^{*} = 4C\,(A+1)^3 ,
  \label{eq:bistar-limit}
\end{equation}
so that $Bi^{*} \sim 4C(A+1)^3\,\eta^{-3} \to \infty$.

Their product,
Fig.~\ref{fig:decomp}(b), therefore first decreases and then rises again, with
a minimum at $\eta \approx 0.4$ where the two logarithmic rates balance.

We emphasize that the two factors are not independent. The effective Biot
number is built from the base gradient, $Bi^{*} = Bi_{\mathrm{conv}} +
4R_d(\eta + A + 1)^3$, and the coupling is strong rather than perturbative: at
$\eta = 0.1$, where $A = -0.69$, neglecting $A$ inside the cube would give
$Bi^{*} \approx 127$ in place of the correct value $6.53$, an error of more
than an order of magnitude. The factorization should therefore be read not as
two independent effects but as two routes by which a {single} nonlinear
surface law acts on the stability problem: the full $T^4$ balance fixes the
base gradient that drives the convection, while the derivative of the same law,
evaluated at the resulting surface temperature, damps the perturbations that
the convection requires. A constant-Biot treatment severs the second route from
the first and loses the minimum entirely.

\begin{table}[htbp]
  \centering
\caption{Transverse rolls: location and characteristics of the minimum of $Ma_c$ in
Fig.~\ref{fig:mac_eta}(b) at each Reynolds number ($Ra=0$, $H=10$~mm). The onset is oscillatory;
$|\lambda_i|$ is the dimensionless angular frequency at neutrality ($\lambda_r=0$), scaled by $U_0/H$,
where $U_0$ is the maximum velocity of the base flow; the dimensional frequency is
$\omega=|\lambda_i|\,U_0/H$.}
  \label{tab:transverse}
  \begin{tabular}{ccccc}
    \hline
    $Re$ & $\eta_{\min}$ & $Ma_c$ & $k_c$ & $|\lambda_i|$ \\
    \hline
    10  & 0.30 & 471.8  & 2.6 & 2.42 \\
    50  & 0.19 & 1020.9 & 3.7 & 3.58 \\
    100 & 0.19 & 1497.2 & 4.6 & 4.51 \\
    \hline
  \end{tabular}
\end{table}

\begin{figure}[htbp]
  \centering
  \includegraphics[width=\textwidth]{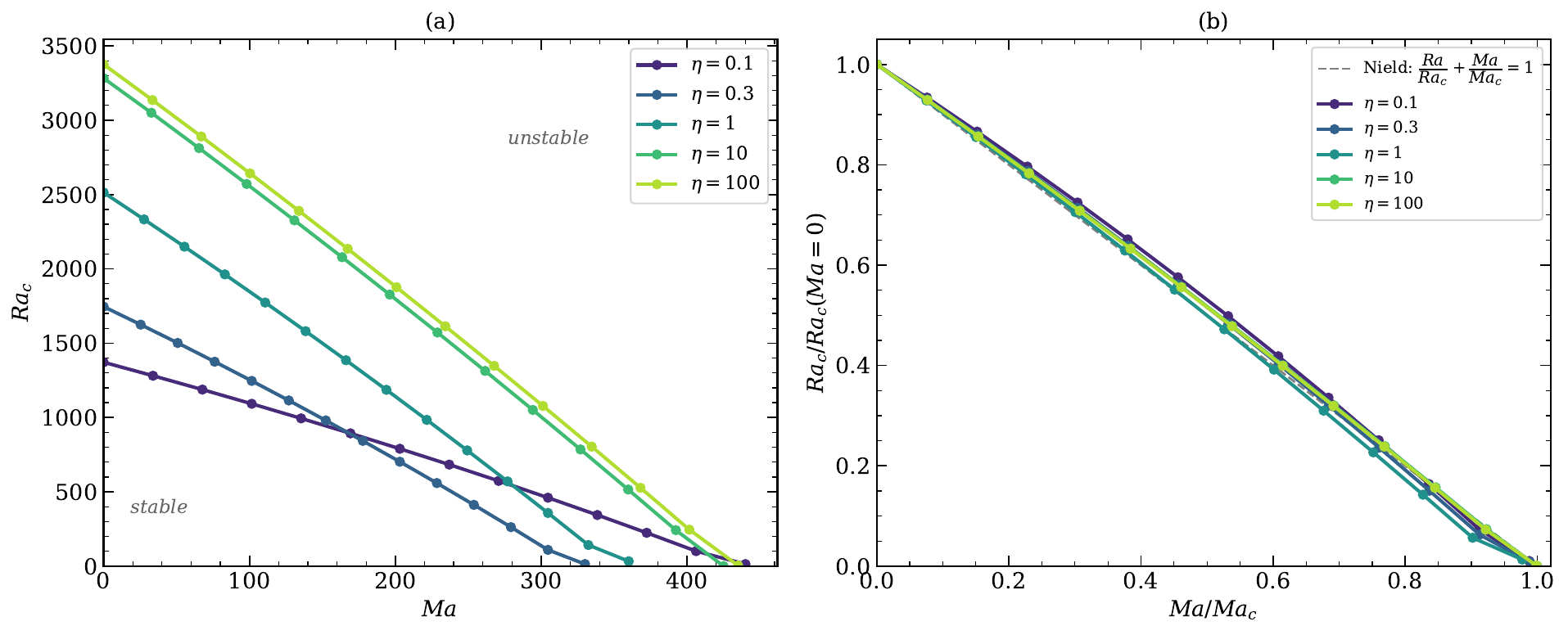}
  \caption{Coupled marginal-stability boundary for the longitudinal mode at
  several $\eta$, $H = 10$~mm, with $Ra$ and $Ma$ treated as independent
  parameters at fixed base state (Nield convention).
  (a)~Critical Rayleigh number $Ra_c$ versus Marangoni number $Ma$; each curve
  runs from the pure-buoyancy threshold $Ra_c$ at $Ma = 0$ to the
  pure-thermocapillary threshold $Ma_c$ where $Ra_c \to 0$. The region below
  each curve is stable.
  (b)~The same curves rescaled by their own thresholds, $Ra_c/Ra_c(Ma{=}0)$
  versus $Ma/Ma_c$, compared with the linear law
  $Ra/Ra_c + Ma/Ma_c = 1$ (dashed).}
  \label{fig:coupled}
\end{figure}

\subsection{Coupled buoyancy--thermocapillary onset}
\label{sec:coupled}

Figure~\ref{fig:coupled} shows the marginal-stability boundary for the selected
(longitudinal) mode at five values of $\eta$. Following Nield~\cite{nield1964},
$Ra$ and $Ma$ are treated as independent stability parameters at fixed base
state (fixed $\eta$); although both groups physically share $\Delta T$ and $H$,
this representation isolates the reinforcement structure of the linear operator. The physically self-consistent onset, in which $Ra$, $Ma$ and $\eta$ co-vary
with $\Delta T$ and $H$, is presented in terms of the critical temperature
difference in Sec.~\ref{sec:deltaTc}.

Figure~\ref{fig:coupled}(a) plots the critical Rayleigh number $Ra_c$ as a
function of the imposed Marangoni number $Ma$. Each curve descends from the
pure-buoyancy threshold $Ra_c$ at $Ma = 0$ to the pure-thermocapillary
threshold $Ma_c$ at which $Ra_c \to 0$, recovering the values of
Figs.~\ref{fig:rac_eta} and~\ref{fig:mac_eta} respectively; the region beneath
each curve is stable. The negative slope expresses the well-known mutual
reinforcement of the two mechanisms: buoyancy and thermocapillarity feed the
same convective cell, so that with both present less of each is required.
Nonlinear radiation shifts the entire boundary, the buoyancy threshold rising
from $Ra_c(Ma{=}0) = 1375$ at $\eta = 0.1$ to $3376$ at $\eta = 100$, so that
the stable region grows by roughly a factor of $2.5$ as the radiative forcing
weakens.

Rescaling each curve by its own thresholds, Fig.~\ref{fig:coupled}(b),
collapses them close to the classical linear law $Ra/Ra_c + Ma/Ma_c = 1$. The
reinforcement is therefore essentially Nield-like even under a nonlinear
radiative surface: the radiation acts predominantly by shifting the two
thresholds $Ra_c(\eta)$ and $Ma_c(\eta)$, rather than by reshaping the coupling
between the mechanisms. Once these threshold shifts are scaled out, only a small
residual $\eta$ dependence remains in the shape of the boundary largest at
$\eta = 0.1$, where the radiative forcing is strongest so that the nonlinear
radiation modifies the {coupling} between buoyancy and thermocapillarity
only weakly, and almost entirely through the individual thresholds.

A structural consequence deserves emphasis. The two thresholds order the
radiation states {differently}: $Ra_c(\eta)$ increases monotonically with
$\eta$ (Fig.~\ref{fig:rac_eta}), whereas $Ma_c(\eta)$ is non-monotonic, with a
minimum near $\eta \approx 0.4$ (Fig.~\ref{fig:mac_eta}). The state
$\eta = 0.1$ therefore has both the {lowest} buoyancy threshold
($Ra_c = 1375$) and one of the {highest} thermocapillary thresholds
($Ma_c \approx 433$, equal to that of $\eta = 100$), and its coupled boundary
consequently has the shallowest slope of the family. As seen in
Fig.~\ref{fig:coupled}(a), it begins below every other curve and crosses them
in turn as $Ma$ increases intersecting $\eta = 0.3$ near $Ma \approx 160$
and $\eta = 1$ near $Ma \approx 280$. Two radiation states therefore admit no
absolute ordering by stability: which of them is the more unstable depends on
the balance of the two driving mechanisms, and hence on position along the
coupled boundary. In this way the coupled figure inherits, and renders visible,
the non-monotonicity established in Sec.~\ref{sec:decomp}.

\subsection{Physical onset: the critical temperature difference}
\label{sec:deltaTc}
The coupled boundary of Sec.~\ref{sec:coupled} treats $Ra$ and $Ma$ as
independent, following Nield. Physically, however, both together with $\eta$
and $R_d$ are fixed by the imposed temperature difference $\Delta T$ and the
layer depth $H$. We therefore recompute the onset of the selected longitudinal
mode self-consistently, taking $\Delta T$ and $H$ as the only free parameters
and letting $Ra$, $Ma$, $\eta$ and $R_d$ co-vary with them through a set of fixed material properties representative of aqueous films in thin film photobioreactor and reported in Table~\ref{tab:props}. In this section
the radiation number carries its full temperature dependence,
$R_d = \varepsilon\sigma_{SB}\Delta T^3 H/k_f$, rather than the fixed-$C$ form
used in the dimensionless sweeps of Figs.~\ref{fig:rac_eta}--\ref{fig:coupled},
since $\Delta T$ is now a variable.

\begin{table}[htbp]
  \centering
  \caption{Fluid properties held fixed for the physical onset of
  Fig.~\ref{fig:dTc}, representative of an aqueous microalgae film. Only
  $\Delta T$ and $H$ are varied; $Ra$, $Ma$, $\eta$ and $R_d$ follow from them.}
  \label{tab:props}
  \begin{tabular}{lll}
    \hline
    Property & Symbol & Value \\
    \hline
    Kinematic viscosity    & $\nu$         & $10^{-6}~\mathrm{m^2\,s^{-1}}$ \\
    Thermal diffusivity    & $\kappa$      & $1.43\times10^{-7}~\mathrm{m^2\,s^{-1}}$ \\
    Conductivity           & $k_f$         & $0.6~\mathrm{W\,m^{-1}\,K^{-1}}$ \\
    Thermal expansion      & $\beta_T$     & $2.1\times10^{-4}~\mathrm{K^{-1}}$ \\
    Surface-tension slope  & $\gamma_T$    & $1.6\times10^{-4}~\mathrm{N\,m^{-1}\,K^{-1}}$ \\
    Dynamic viscosity      & $\mu$         & $10^{-3}~\mathrm{Pa\,s}$ \\
    Density                & $\rho$        & $10^{3}~\mathrm{kg\,m^{-3}}$ \\
    Emissivity             & $\varepsilon$ & $0.95$ \\
    Convective coefficient & $h_{conv}$    & $10~\mathrm{W\,m^{-2}\,K^{-1}}$ \\
    Ambient temperature    & $T_{amb}$     & $298~\mathrm{K}$ \\
    Prandtl number         & $Pr$          & $7$ \\
    \hline
  \end{tabular}
\end{table}


Because $Ra\propto \Delta T,H^3$ and $Ma\propto \Delta T,H$, their ratio is independent of $\Delta T$. We therefore define the dynamic Bond number as
\begin{equation}
Bo_d \equiv \frac{Ra}{Ma}
= \frac{g\beta_T\rho,H^2}{\gamma_T},
\label{eq:bond}
\end{equation}
which, for fixed material properties, depends only on the layer depth $H$. At fixed $H$, increasing $\Delta T$ increases both $Ra$ and $Ma$ linearly, so the physical states trace a ray in the $(Ra,Ma)$ plane,
\begin{equation}
Ma=\frac{Ra}{Bo_d},
\end{equation}
with $\Delta T$ providing the parameter along this ray. Thus, although the slope of the ray is determined solely by $Bo$, its distance from the origin increases with $\Delta T$. The onset temperature difference $\Delta T_c(H)$ is the value of $\Delta T$ at which this ray first intersects the neutral boundary of the selected longitudinal mode, with the onset minimized over the wavenumber.

\begin{figure}[htbp]
  \centering
  \includegraphics[width=\textwidth]{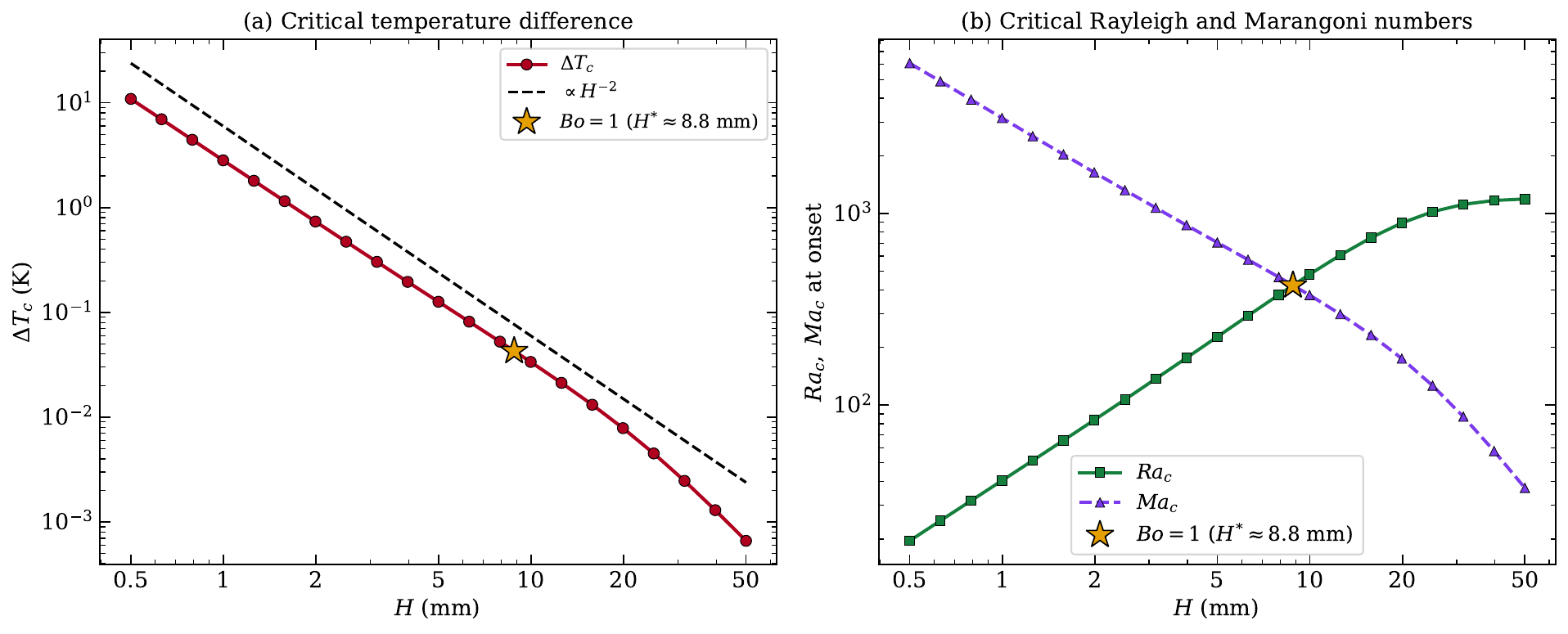}
\caption{Physically self-consistent onset of the longitudinal mode, with
  $\Delta T$ and $H$ the only free parameters and $Ra$, $Ma$, $\eta$ and $R_d$
  co-varying with them. (a)~Critical temperature difference $\Delta T_c$ versus
  layer depth $H$; the dashed line marks the $\Delta T_c \sim H^{-2}$ scaling of
  thermocapillary onset with a base gradient $|A|\propto H$.
  (b)~Critical Rayleigh and Marangoni numbers at onset, equal at the dynamic
  Bond number $Bo_d = 1$ ($H^{*} \approx 8.8$~mm), where buoyancy and
  thermocapillary forces are of equal magnitude.}
  \label{fig:dTc}
\end{figure}

Figure~\ref{fig:dTc}a shows $\Delta T_c(H)$, which decreases from $\approx 11$~K at $H=0.5$~mm to below
$10^{-3}$~K at $H=50$~mm, {following $\Delta T_c\sim H^{-2}$ for $0.5\lesssim H\lesssim 12$~mm. This scaling
originates in the thickness dependence of the base state. At onset $\eta\gg 1$, so the radiative term in
Eq.~\eqref{eq:A-nonlinear} linearises and the base gradient reduces to $A=-Bi/(1+Bi)$, as in
Eq.~\eqref{eq:Thetab-lin}, with $Bi=Bi_{conv}+4C=(h_{conv}+4\varepsilon\sigma_{SB}T_{amb}^3)H/k_f\propto H$.
When the onset is thermocapillary, the critical Marangoni number based on the temperature drop across the
liquid, $|A|\,\Delta T$, remains close to Pearson's value, $Ma_c|A|\approx 80$, so that $Ma_c\sim 1/|A|$.
With $Ma_c\propto\Delta T_c H$ and $|A|\simeq Bi\propto H$ for $Bi\ll 1$, this gives $\Delta T_c\sim H^{-2}$.
For $H\gtrsim 12$~mm, $|A|$ departs from $Bi$ and buoyancy starts to contribute, and the local slope
steepens from $-2$ towards $-3$.}

The critical temperature contrasts are minute and the corresponding onset always lies at large $\eta$,
deep in the near-linear regime, so that in a thin radiating film convective onset is reached under even
modest thermal forcing.


\subsection{Energy budget at onset}
\label{energybudget}

\begin{figure}[htbp!]
  \centering
  \includegraphics[width=0.7\textwidth]{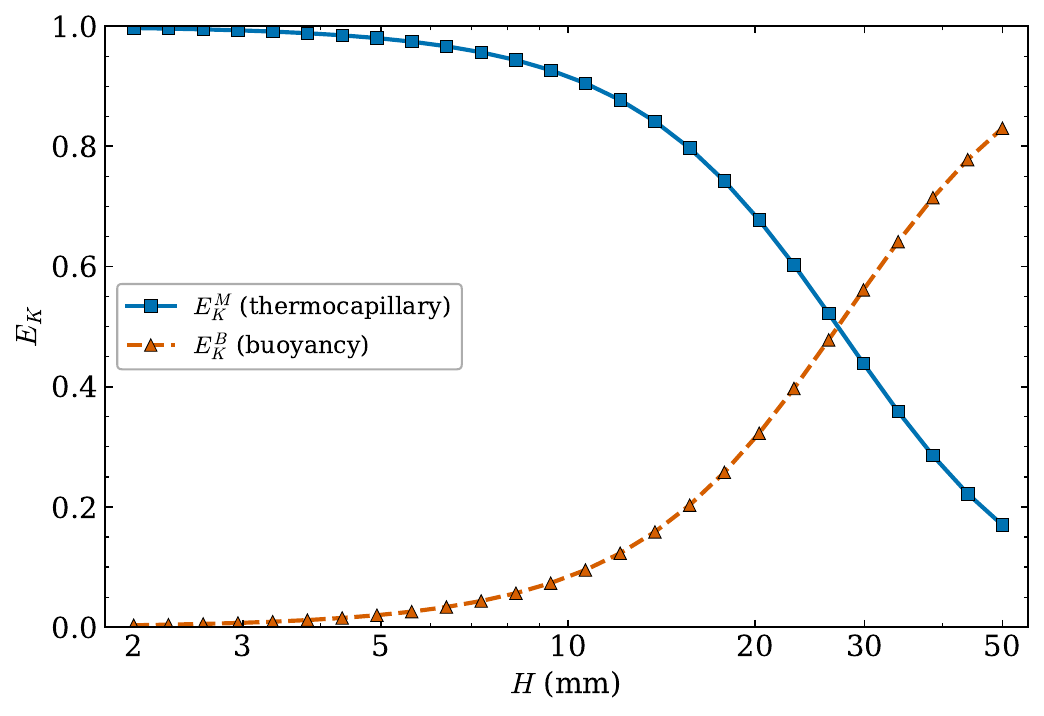}
  \caption{{Normalized kinetic-energy budget of the critical longitudinal mode along the physically
  self-consistent onset, as a function of the layer depth $H$: thermocapillary work $E_K^{M}$ and buoyancy
  work $E_K^{B}$, normalized by the viscous dissipation $|e_K^{diff}|$, so that $E_K^{B}+E_K^{M}=1$
  [Eq.~\eqref{eq:budget}].}}
  \label{fig:budget}
\end{figure}

{To identify the mechanism driving the critical mode, the kinetic-energy budget of the neutral
longitudinal mode is evaluated \textit{a posteriori}, following \cite{RAZA2026105660}. Multiplying
Eq.~\eqref{eq:OS} by $\bar{w}$, integrating over the layer, integrating by parts, using the boundary
conditions, and taking the real part give
\begin{equation}
    \Re(\lambda)\, e_K = e_K^{B} + e_K^{M} + e_K^{diff},
\end{equation}
with $\|f\|^2=\int_{-1/2}^{1/2}|f|^2\,d\mathcal{Z}$ and
\begin{eqnarray}
   e_K        &=& \|Dw\|^2 + k^2\|w\|^2,\\
   e_K^{B}    &=& \frac{Ra}{Re^2Pr}\,k^2 \int_{-1/2}^{1/2} \Re\left[\Theta\,\bar{w}\right] d\mathcal{Z},\\
   e_K^{M}    &=& -\frac{k^2}{Re}\,\frac{Ma}{Pe}\, \Re\left[\Theta\, D\bar{w}\right]_{\mathcal{Z}=1/2},\\
   e_K^{diff} &=& -\frac{1}{Re}\left(\|D^2w\|^2 + 2k^2\|Dw\|^2 + k^4\|w\|^2\right),
\end{eqnarray}
where overbars denote the complex conjugate and $\Re$ the real part. Note that
$e_K=k^2\int_{-1/2}^{1/2}\left(|v|^2+|w|^2\right)d\mathcal{Z}$ is proportional to the kinetic energy of the
cross-flow motion, since the continuity equation~\eqref{eq:nm1} gives $v=(i/k)\,Dw$ for longitudinal rolls;
$e_K^{B}$ is the work of buoyancy in the bulk, $e_K^{diff}$ the viscous dissipation, and $e_K^{M}$ the work
of thermocapillary stresses, which arises from the boundary term at the free surface through the
tangential-stress condition. At neutrality ($\Re(\lambda)=0$), normalizing by $|e_K^{diff}|$ gives
\begin{equation}
   E_K^{B} + E_K^{M} = 1,
   \label{eq:budget}
\end{equation}
with $E_K^{B}=e_K^{B}/|e_K^{diff}|$ and $E_K^{M}=e_K^{M}/|e_K^{diff}|$; this condition is verified to the
fifth digit.

The sign of each contribution determines whether it destabilizes (positive) or stabilizes (negative) the
base state. The viscous dissipation $e_K^{diff}$ is negative definite and is the only stabilizing term. The
buoyancy work $e_K^{B}$ is positive whenever the layer is heated from below, since the thermal budget gives
$\int\Re[w\bar{\Theta}]\,d\mathcal{Z}>0$ for $D\Theta_b<0$. The thermocapillary work $e_K^{M}$ has no definite
sign a priori, but is found positive at all depths: warm fluid reaching the surface lowers the surface tension
locally, and the resulting surface flow reinforces the roll.

Figure~\ref{fig:budget} shows $E_K^{B}$ and $E_K^{M}$ along the physically self-consistent onset of
Fig.~\ref{fig:dTc}, as functions of the layer depth $H$. Both contributions are positive, so that buoyancy and
thermocapillarity act cooperatively against the viscous dissipation. The thermocapillary work dominates in
thin layers and remains the main contribution well beyond the depth $H^{*}\approx8.8$~mm at which $Bo_d=1$;
the two contributions become equal only at $H\approx27$~mm, beyond which buoyancy dominates.}

\subsection{Validity of the non-deformable free surface}\label{sec:deformability}

{The free surface is taken as non-deformable, $W=0$ at $Z=1/2$, which removes the normal-stress balance
from the problem and assumes that the interface remains flat. This is justified when the stresses that could
deflect the interface are small compared with the restoring effects of surface tension and gravity, measured
by the (static) Bond number $Bo=\rho gH^2/\sigma$, which should not be confused with the dynamic Bond number
$Bo_d=Ra/Ma$ of Section~V.E comparing the buoyancy and thermocapillary driving forces. The stresses generated by
the convection are measured by the crispation number $Cr=\mu\kappa/(\sigma H)$, which gives a deflection
$h/H=O\big(Cr/(Bo+k^2)\big)$, and those exerted by the base flow by the capillary and Weber numbers,
$Ca=\mu U_0/\sigma=Cr\,Pe$ and $We=\rho U_0^2H/\sigma=Ca\,Re$. When these numbers are small, the normal-stress
condition decouples from the disturbance problem, while the Marangoni stress, which does not depend on $Cr$,
is retained; \citet{perezgarcia1991} showed that the critical Marangoni number then changes by less than
$0.02\,\%$ for $Cr\le10^{-5}$.

Table~\ref{tab:deformation} gives these groups for aqueous films of depth 1--20~mm, which covers the
photobioreactor channel motivating this work ($H=5$--$20$~mm). In this range $Cr=O(10^{-7}$--$10^{-6})$, so
that $h/H<10^{-6}$, and the base-flow stresses remain small ($Ca\le1.4\times10^{-3}$, $We\le0.14$ for
$Re=100$). The non-deformable surface is therefore the consistent leading-order description.

Deformation becomes important only through a long-wave mode, whose threshold for $k\to0$ is
$Ma=2Bo/(3Cr)$ \citep{smith1966,perezgarcia1991}; it precedes the finite-wavelength mode studied here when
$Cr>Cr_c=2Bo/(3Ma_c)$. Setting $Cr=Cr_c$ defines the critical depth $H_{\mathrm{def}}$ below which the
surface can no longer be treated as flat; since $\sigma$ cancels,
$H_{\mathrm{def}}=(3\,Ma_c\,\nu\kappa/2g)^{1/3}\approx0.4$~mm (with $Ma_c=2760$), below all depths considered.
This estimate, obtained for an insulating surface, is conservative here, since the radiative and convective
losses ($Bi^*\geq Bi_{conv}+4C\approx0.26$, Eq.~\eqref{eq:Bi-star}) damp the surface temperature
perturbations that drive the long-wave mode.}

{
\begin{table}[htbp!]
  \centering
  \begin{tabular}{ccccc}
    \hline
    $H$ (mm) & $Cr$ & $Cr_c$ & $Ca$ & $We$ \\
    \hline
    1  & $2.0\times10^{-6}$ & $3.3\times10^{-5}$ & $1.4\times10^{-3}$ & 0.14 \\
    5  & $3.9\times10^{-7}$ & $8.1\times10^{-4}$ & $2.8\times10^{-4}$ & 0.028 \\
    10 & $2.0\times10^{-7}$ & $3.3\times10^{-3}$ & $1.4\times10^{-4}$ & 0.014 \\
    20 & $9.8\times10^{-8}$ & $1.3\times10^{-2}$ & $6.9\times10^{-5}$ & 0.0069 \\
    \hline
  \end{tabular}
 \caption{{Crispation number $Cr$, critical crispation number $Cr_c=2Bo/(3Ma_c)$, with $Bo=\rho gH^2/\sigma$
  the static Bond number, capillary number $Ca$ and Weber number $We$ for an aqueous film
  ($\mu=10^{-3}$~Pa\,s, $\nu=10^{-6}$~m$^2$\,s$^{-1}$, $\kappa=1.43\times10^{-7}$~m$^2$\,s$^{-1}$,
  $\sigma=0.073$~N\,m$^{-1}$), with $Ma_c=2760$, $Re=100$ and $Pr=7$.}}
  \label{tab:deformation}
\end{table}
}

\section{Conclusion}
\label{sec:conclusion}

We investigated the linear stability of a Poiseuille--Rayleigh--B\'enard--Marangoni film with a radiative
free surface, motivated by thin-film photobioreactors. Which rolls appear first is settled by the base flow.
{For the Reynolds numbers considered ($Re\leq100$), longitudinal rolls ($k_x=0$) are selected at onset: the
shear enters only through $k_x=k\cos\theta$, so that a roll of orientation $\theta$ behaves as a transverse
roll at the reduced Reynolds number $Re\cos\theta$, while the longitudinal mode is untouched}; the Poiseuille
flow thus orients the first convective cells without itself destabilizing the layer. The role of radiation is
more subtle, since it enters through the base state and affects the two driving mechanisms in opposite ways.
The buoyancy threshold $Ra_c(\eta)$ decreases monotonically as $\eta$ falls, so that stronger radiative loss is
purely destabilizing, whereas the thermocapillary threshold $Ma_c(\eta)$ is non-monotonic, with a minimum near
$\eta\approx0.4$. There a destabilizing steepening of the base gradient is balanced against a stabilizing
growth of the surface damping, which diverges as $\eta\to0$, both stemming from the same $T^4$ law. This
competition also settles whether a nonlinear radiation model is needed: the minimum it produces is a signature
of the nonlinearity that a constant-Biot model cannot reproduce, and such a model is recovered only in the
near-linear regime $\eta\gg1$. The nonlinear condition therefore becomes essential when the imposed
temperature contrast approaches the ambient temperature, i.e.\ for $\eta\lesssim4$. The strongly nonlinear
range $\eta\lesssim1$, where the minimum lies, demands contrasts of several hundred kelvin {and lies outside
the aqueous range; it is presented as a theoretical parameter study, whose relevance to high-temperature
films remains to be assessed which might required to revisit the present mathematical model and with realistic material properties}. Finally, these regimes acquire concrete
meaning once $\eta$ is read as a temperature ratio (with $T_{amb}=298$~K for an aqueous system). The physically
self-consistent onset $\Delta T_c(H)$ falls approximately as $H^{-2}$ for $0.5\lesssim H\lesssim 12$~mm{, a
scaling that results from thermocapillary onset combined with a base gradient proportional to $H$}: aqueous
photobioreactors, with modest contrasts ($\Delta T\lesssim 30$~K), sit in the linear range $\eta\gtrsim 10$,
where this critical temperature difference is small, below $1$~K for $H\gtrsim 2$~mm. Whether this convection enhances mixing or culture
productivity cannot be inferred from a linear analysis and requires nonlinear simulations and experiments.

The above findings clarify the role of radiative heat transfer in the stability of
Poiseuille--Rayleigh--B\'enard--Marangoni films and quantify the differences between linearized and fully
nonlinear Stefan--Boltzmann radiation. They provide a quantitative foundation for future nonlinear theoretical
and numerical analyses, which should also account for a deformable free surface in very thin films,
{volumetric absorption of light within the culture}, surface-active compounds released by microalgae, which
may modify the thermocapillary forcing, and temperature-dependent properties at high temperatures. They also
provide a basis for the experimental study of thin-film photobioreactors that motivated this work and is
currently underway.

\section{Acknowledgments}
The authors gratefully acknowledge the support and funding provided by the Carnot institutes ISIFoR and M.I.N.E.S within the framework of the BioACE project.

\bibliography{Bib}

\end{document}